\ifdefined\pdfminorversion\pdfminorversion=7\relax\fi
\documentclass[aps,prl,reprint,superscriptaddress,floatfix,notitlepage,amsmath,amssymb,nofootinbib]{revtex4-2}
\usepackage{graphicx,booktabs,bm}
\usepackage[unicode,hidelinks]{hyperref}
\hypersetup{pdftitle={What Scattering Reveals about Two-Photon Bound States in the Continuum},pdfauthor={Shuangteng Lei, Tianxin Li, Wei Lu}}
\begin{document}

\title{What Scattering Reveals about Two-Photon Bound States in the Continuum}

\author{Shuangteng Lei}
\affiliation{State Key Laboratory of Infrared Physics, Shanghai Institute of Technical Physics, Chinese Academy of Sciences, Shanghai 200083, China}
\affiliation{University of Chinese Academy of Sciences, Beijing 100049, China}
\author{Tianxin Li}
\email[Corresponding author: ]{txli@mail.sitp.ac.cn}
\affiliation{State Key Laboratory of Infrared Physics, Shanghai Institute of Technical Physics, Chinese Academy of Sciences, Shanghai 200083, China}
\affiliation{University of Chinese Academy of Sciences, Beijing 100049, China}
\author{Wei Lu}
\email[Corresponding author: ]{luwei@mail.sitp.ac.cn}
\affiliation{State Key Laboratory of Infrared Physics, Shanghai Institute of Technical Physics, Chinese Academy of Sciences, Shanghai 200083, China}
\affiliation{University of Chinese Academy of Sciences, Beijing 100049, China}
\affiliation{School of Physical Science and Technology, ShanghaiTech University, Shanghai 201210, China}

\begin{abstract}
Two-photon bound states in the continuum (BICs) leave no pole residue at the ports. We show that their multiplicity is encoded in how eigenvalues cross zero. In lossless onsite Kerr networks, we resolve these crossings in the two-photon response using single-photon scattering. At fixed interaction, finitely many suitably chosen exact complex amplitudes determine all open-band BIC energies and multiplicities. For one lead, distinct nonzero contact-weighted Kerr shifts also fix the dark subspace. Four networks with identical scattering yield one-photon reduced states of rank two or three.
\end{abstract}
\maketitle

Two photons can bind to each other and travel together along a waveguide \cite{29,32}. Interactions can also localize both particles within a scattering continuum \cite{3,4,rieck}. Intensity correlations have been used to simulate two-body edge states in the continuum \cite{sim}. Here both photons remain localized in a network that binds neither photon alone. For this two-photon bound state in the continuum (BIC), the destructive interference that suppresses radiation \cite{1,2,hsur} also cancels the pole residue at the ports. What, then, can scattering reveal about the energy, multiplicity, and internal structure of the bound pair?

Local probes require access to the confined field \cite{gansch,dong}. Spectroscopy of interacting photons \cite{34} can miss states orthogonal to the probe. Selective control can access dark states \cite{zanner,holz}, and proposals for populating BICs include photon scattering \cite{calajo,mag} and time-dependent control \cite{ctrl}. Boundary measurements can recover Hamiltonian parameters \cite{burg,ma}, but the correlation-based inversion of Saxena \textit{et al.} assumes that the effective one- and two-excitation Hamiltonians have no bound states \cite{14}. Tuning the interaction can shift a bound level \cite{3}. Changing a single Kerr shift can destroy the original BIC and create another at a different energy [Fig.~\ref{fig:replacement}(a)--(c) of the Supplemental Material \cite{supp}]. Can scattering reveal the pair at fixed interaction?

\begin{figure}[!tb]
\centering\includegraphics[width=86mm]{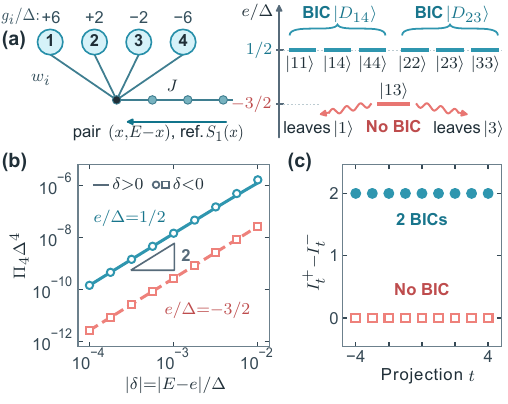}
\caption{\label{fig:local}One network, two quadratic zeros. (a) The bare energies $(-11,-3,5,13)\Delta/4$ and Kerr shifts $(6,2,-2,-6)\Delta$ align all four $|ii\rangle$ with $|14\rangle$ and $|23\rangle$ at $e=\Delta/2$. All four modes couple with $w_i=\Delta/2$ to a common lead of hopping $J=2\Delta$. (b) Scaled singular-value product $\Pi_4\Delta^4=|\det S_{2,c}|\Delta^4$ versus $|\delta|=|E-e|/\Delta$. Lines and open symbols denote positive and negative detunings, respectively; the triangle marks slope two. (c) At $|\delta|=10^{-4}$, the net positive-eigenvalue jump $I_t^+-I_t^-$ equals two across all nine projections at $e=\Delta/2$ and zero at $e=-3\Delta/2$ [Eq.~\eqref{eq:localjump}].}
\end{figure}

In photonic crystal slabs, radiation vanishes at a BIC, yet the surrounding far-field polarization forms a vortex \cite{zhen,doel}. Optical BICs can also occur where lines of degenerate scattering eigenvalues intersect \cite{nodal}. Guided by these observations, we vary the total photon energy to probe the vicinity of a dark state. In Fig.~\ref{fig:local}, the determinant magnitude of the connected scattering matrix vanishes quadratically at two energies. One supports two BICs and the other none. The magnitude cannot distinguish a crossing from a tangency. Even with complex amplitudes, eigenvalues depend on the relative phases of incoming and outgoing channels. Single-photon scattering supplies a common phase reference. Signed eigenvalue crossings in Hermitian projections of the aligned response reveal the dark multiplicity at each energy.

\begin{figure*}[!t]
\centering\includegraphics[width=178mm]{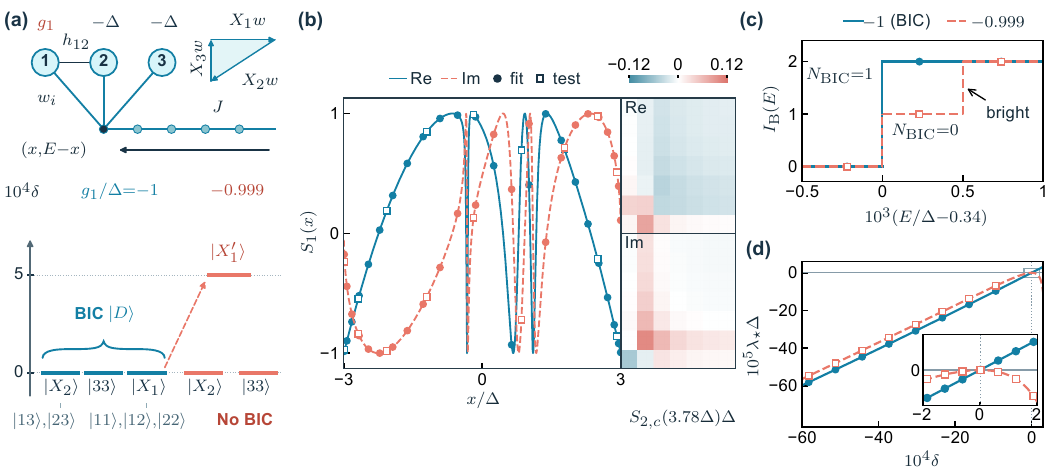}
\caption{\label{fig:darkblind}Locating a dark pair from scattering. (a) Three modes share a lead with $w=(1,1,2)^T\Delta/4$, $J=3\Delta/2$ and $h_{12}=3\Delta/7$. At equal shifts $|D\rangle$ is a dark superposition of three core states at $E_\star=0.34\Delta$; the small kets label occupations and $X'_1$ is the shifted branch. Here $\delta=(E-E_\star)/\Delta$. (b) Single-photon reflection and the held-out kernel $S_{2,c}(3.78\Delta)\Delta$ at equal shifts. Input and output partition indices increase to the right and upward, respectively. (c) Boundary count $I_{\mathrm B}=n_-(G_0-G)$ reconstructed from the fit kernels after removing the leads. (d) Near-zero eigenvalue $\lambda_\star$ of $\mathrm{Re}\,Z$ plotted as $10^5\lambda_\star\Delta$ from direct calculation (lines) and synthetic port reconstruction (symbols). The inset resolves the crossing and tangency for $|10^4\delta|\le 2$. Colors in (c) and (d) label $g_1/\Delta$.}
\end{figure*}

The crossing test presupposes a known energy. How can we locate dark levels between samples? In general, identical scattering can coexist with different bound-state energies \cite{baye,kuri}. A nonlocal projector onto a dark pair can shift its energy without changing any scattering amplitude [Fig.~\ref{fig:foil}(b)]. In the two-photon sector, however, an onsite Kerr interaction acts only on doubly occupied sites \cite{mott}. This restriction allows us to reconstruct all dark energies and their multiplicities in the open band from finitely many exact scattering samples after removing the known lead response [Fig.~\ref{fig:darkblind}].

\begin{figure}[!t]
\centering\includegraphics[width=86mm]{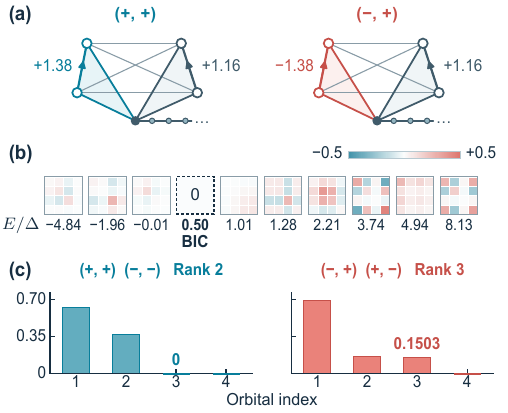}
\caption{\label{fig:equal}Two occupation spectra for one scattering response. (a) Arrows orient each loop from the contact through sites $v_i,u_i$ and back. The labels give the gauge-invariant phase $\arg(\bar w_{u_i}h_{u_i v_i}w_{v_i})$ in radians. (b) Boundary residues $B^\dagger\Pi_e B$ in a common basis, with $\Pi_e$ the spectral projector of $H$ at $e$ [Sec.~\hyperref[sec:new5]{S5}]. The BIC at $\Delta/2$ has zero residue. (c) Natural occupations for the two conjugate pairs.}
\end{figure}

Once the spectrum is known, how much can we recover about the bound states themselves? For a single lead, distinct nonzero contact-weighted Kerr shifts allow us to determine the physical site axes from the boundary response and recover the entire dark subspace, including the doublet in Fig.~\ref{fig:local}. In Fig.~\ref{fig:equal} these weights coincide in pairs. We classify all four onsite realizations compatible with the same one- and two-photon scattering amplitudes. Each supports a single BIC at the same energy. The four realizations fall into two classes according to whether the bound pair requires two or three single-photon modes.

\textit{Two zeros of the same order.}\enspace In Fig.~\ref{fig:local}(a) four modes couple equally to a single lead. For a single nonlinear mode whose local spectral density vanishes only at isolated energies, Ref.~\cite{9} excludes a two-photon BIC with nonzero occupation of the interacting pair state. Here all four modes are nonlinear, so distinct double occupations can radiate into the same channel. The shifts bring all four double occupations $|ii\rangle$ to the same energy $2\epsilon_i+g_i=\Delta/2$, where $\epsilon_i$ is the bare site energy and $\Delta$ is the energy unit. Two split states, $|14\rangle$ and $|23\rangle$, also lie there. Here $|ij\rangle$ places one photon in each of two distinct modes. These six degenerate states yield two independent dark combinations, one for $ij=14$ and one for $ij=23$,
\begin{equation}\label{eq:pair}
|D_{ij}\rangle=(|ii\rangle-\sqrt{2}|ij\rangle+|jj\rangle)/2.
\end{equation}

Consider an escaping photon that leaves its partner in mode $i$. Emission from $|ii\rangle$ carries a Bose factor $\sqrt{2}$, exactly canceled by the coefficient of $|ij\rangle$ when the photon in $j$ escapes. Exchanging $i$ and $j$ gives the same cancellation. At $-3\Delta/2$ the only core state is $|13\rangle$. The remaining photon now identifies which mode emitted, so the two paths cannot interfere.

Figure~\ref{fig:local}(b) shows $|\det S_{2,c}|$ for the connected two-photon scattering matrix. At $-3\Delta/2$ one channel decouples linearly on entry and exit, giving a quadratic zero. At $\Delta/2$ two channels decouple on each side. The two internal poles remove two of the four powers of detuning [Eq.~\eqref{eq:laworder}], again leaving a quadratic zero. Even two linearly vanishing singular values can occur without a BIC [Sec.~\hyperref[sec:new2]{S2}].

\textit{Counting BICs through signed crossings.}\enspace A magnitude loses the distinction between crossing zero and turning back. To recover the sign we need a phase reference.

Consider a lossless, number-conserving network of $n$ modes with single-photon Hamiltonian $h=h^\dagger$ and bare energies $\epsilon_i=h_{ii}$. An $n\times p$ matrix $W$ couples the modes to $p$ identical semi-infinite leads of known hopping $J$. We assume the full single-photon Hamiltonian has no point spectrum. A pair in the core has a symmetric amplitude matrix $X=X^T$ with $N_2=n(n+1)/2$ independent entries. The free and interacting pair Hamiltonians obey
\begin{equation}\label{eq:core}
H_0X=hX+Xh^T,\qquad H=H_0+V.
\end{equation}

The onsite interaction $V=\sum_i g_i|ii\rangle\langle ii|$ shifts only double occupations. When one photon escapes, the remaining photon has amplitudes $X\overline W$ up to normalization. Each column corresponds to one lead. A BIC at energy $e$ in the open band $(-4J,4J)$ satisfies
\[ HX=eX,\qquad X\overline W=0. \]
The pair is stationary and emission cancels for every state of the remaining photon. For one real coupling vector $w$ this gives $Xw=0$, as in Eq.~\eqref{eq:pair}. Conversely, normalizability and the absence of single-photon bound channels confine any BIC to the core [Sec.~\hyperref[sec:new1]{S1}]. We write $W_2^\dagger X=X\overline W$ for the emission map and $b$ for its rank.

Varying the split $(x,E-x)$ at fixed $E$ changes how strongly the photons reach each site, even in one lead. Subtracting independent propagation and factoring out the energy delta function gives $S_{2,c}$ \cite{22,23,15}. For phase-sensitive measurements \cite{17,16,le} with matched splits in one lead, independent scattering supplies the reference $S_1(x)S_1(E-x)$. With all channel pairs the alignment matrix $R$ has blocks $S_1(x)\otimes S_1(E-x)$.

For different input and output splits, $S_1$ determines the free incoming and outgoing pair amplitudes $U_\pm$ in the core up to a common basis rotation \cite{20,21}. With $b$ independent channels on each side, both sets span the same space [Sec.~\hyperref[sec:new1]{S1}]. Each column of the $N_2\times b$ matrices $U_\pm$ gives the free core amplitudes for one energy split and channel pair. The rotation cancels in $U_-R=U_+$, fixing a generally nonunitary $R$. The aligned response is
\begin{equation}\label{eq:factor}
Z(E)=\frac{R^\dagger S_{2,c}(E)}{-2\pi i}=\Phi_+\mathcal M^{-1}\Phi_+^\dagger.
\end{equation}
Here $\Phi_+^\dagger$ gives the incoming amplitudes on $|ii\rangle$ with $g_i\ne0$. In this basis $\mathcal M_{ij}=\delta_{ij}/g_i-\langle ii|\mathcal G^+(E)|jj\rangle$, where $\mathcal G^+$ is the retarded free pair Green function in the core with leads attached [Eq.~\eqref{eq:lawlegs}]. The pair propagates through $\mathcal M^{-1}$ and exits through $\Phi_+$. Alignment makes entry and exit couplings adjoints. A linearly vanishing coupling contributes $(E-e)^2$. An internal pole $1/(E-e)$ leaves a linear zero and a sign reversal.

In several channels a single projection of the complex response can produce an accidental crossing. We vary the projection using the same data. With $\mathrm{Re}\,Z=(Z+Z^\dagger)/2$ and $\mathrm{Im}\,Z=(Z-Z^\dagger)/(2i)$, define for real $t$
\begin{equation}\label{eq:localnum}
I_t(E)=n_+\!\left(\mathrm{Re}\,Z-t\,\mathrm{Im}\,Z\right),
\end{equation}
where $n_+$ counts positive eigenvalues. An upward crossing adds one, a downward crossing subtracts one, and a tangency adds none.

For a dark pair $X$ at $e$, let $v$ be the coordinates of $VX$ in the active double-occupation basis. Near $e$,
\[ v^\dagger\mathcal M(E)v=(E-e)\|X\|^2+O((E-e)^2). \]
Every dark combination has a real, positive slope [Eq.~\eqref{eq:lawgram}]. At nearby regular energies the port projection equals $\mathrm{Re}\,\mathcal M+t\,\mathrm{Im}\,\mathcal M$ multiplied on the left by a full-column-rank matrix and on the right by its adjoint [Eq.~\eqref{eq:lawreg}]. This preserves positive and negative eigenvalue counts, so the dark crossings add. Other channels can affect the jump for at most $b$ values of $t$ [Sec.~\hyperref[sec:new2]{S2}]. For any $2b+1$ distinct projections, set $I_t^\pm=I_t(e\pm\delta\Delta)$. Taking the median gives
\begin{equation}\label{eq:localjump}
N_{\mathrm{BIC}}(e)=\lim_{\delta\downarrow0}\mathrm{median}_t\,[I_t^+-I_t^-].
\end{equation}

In Fig.~\ref{fig:local}(c), all nine projections $t=-4,\ldots,4$ reuse two $4\times4$ matrices per candidate, one on each side. All give a jump of two at $\Delta/2$ and zero at $-3\Delta/2$. The test requires complete, energy-resolved complex amplitudes and a finite, continuous free pair propagator whose spectral density near $e$ is exhausted by the open two-photon channels [Eq.~\eqref{eq:density}].

\textit{Locating unknown dark levels.}\enspace How can we locate a level between samples when it leaves no pole residue? Removing the lead continuum leaves a finite core whose response is rational in energy.

Let $B$ contain an orthonormal basis for the $b$ pair directions that couple to the leads. The isolated boundary Green function is $G(z)=B^\dagger(z-H)^{-1}B$. Replacing $H$ by $H_0$ gives the free reference $G_0$.

Single-photon scattering calibrates the lead self-energy $\Sigma_B$ and propagation to the boundary. Adding the correction from $S_{2,c}$ to the free open response gives $G_{\mathrm{op}}$ [Eq.~\eqref{eq:invert1}]. Solving the Dyson equation $G_{\mathrm{op}}=G+G_{\mathrm{op}}\Sigma_B G$ for the isolated response yields
\begin{equation}\label{eq:strip}
G=(\mathbf 1_b+G_{\mathrm{op}}\Sigma_B)^{-1}G_{\mathrm{op}}.
\end{equation}

For at most $n_{\max}$ modes, $2n_{\max}$ regular single-photon energies fix the linear core up to a unitary rotation. The $N_2-b$ internal directions bound the degree needed for rational interpolation [Sec.~\hyperref[sec:new3]{S3}]. Thus $2(N_2-b)+1$ regular pair energies suffice to determine $G$ exactly. Each requires $b^2$ complex amplitudes between independent channels with disjoint input and output splits. For one lead and $n=n_{\max}=3$, six single-photon and seven pair energies suffice. A five-mode test recovers two dark levels at the stated sampling bound [Sec.~\hyperref[sec:new4]{S4}].

Boundary probes can miss part of a degenerate eigenspace \cite{texier,26}. The residue rank $N_{\mathrm{vis}}(e)$ of $G$ counts independent boundary projections of the eigenspace and is zero at regular energies. Comparing $G$ with $G_0$ gives the full count.

A nonlocal interaction can shift a dark pair independently of the boundary. An onsite Kerr shift acts through $|ii\rangle$. Along the shortest escape path from this configuration, the photon left behind labels the source site $i$. The transfer amplitudes from different sites are therefore linearly independent at generic energies [Eq.~\eqref{eq:leadterm}], even when their superposition is dark at $e$.

Block elimination then relates $I_{\mathrm B}(E)=n_-(G_0-G)$ to the full spectrum [Eq.~\eqref{eq:schur}]. This negative eigenvalue count equals the interacting level count below $E$ minus the free count, up to a constant. Its jump corrects the free multiplicity $N_0(e)=\dim\ker(e-H_0)$ to give the total. Subtracting visible states leaves
\begin{equation}\label{eq:global}
N_{\mathrm{BIC}}(e)=N_0(e)+I_{\mathrm B}(e^+)-I_{\mathrm B}(e^-)-N_{\mathrm{vis}}(e).
\end{equation}
\begingroup\clubpenalty=10000 Candidate energies occur at poles of either response or where $G_0-G$ falls below its generic rank [Sec.~\hyperref[sec:new3]{S3}]. Where both responses are regular, the jump alone counts the BICs [Fig.~\ref{fig:regular}].\par\endgroup

Both networks in Fig.~\ref{fig:darkblind} have visible rank two at $E_\star=0.34\Delta$. For $g_i=-\Delta$, three degenerate states emit into two independent directions. Their amplitudes cancel in $X_1w+X_2w+X_3w=0$, with $|X_3\rangle=|33\rangle$ [Fig.~\ref{fig:darkblind}(a)]. In the control, $g_1=-0.999\Delta$ lifts $X_1$ by $4.998\times10^{-4}\Delta$. The remaining two states cannot cancel [Sec.~\hyperref[sec:new4]{S4}].

We fit each network to 24 synthetic reflections and 16 connected $7\times7$ kernels spanning three directions per side, reserving the kernel in Fig.~\ref{fig:darkblind}(b) for testing. Without site parameters or a target energy, rational interpolation \cite{18} locates the sole BIC at $0.34\Delta$ for equal shifts. The nearest fit energy is $0.31\Delta$. Across $E_\star$, $I_{\mathrm B}$ jumps by two at equal shifts and by one in the control [Fig.~\ref{fig:darkblind}(c)]. Both have $N_0=1$ and $N_{\mathrm{vis}}=2$. Equation~\eqref{eq:global} gives $1+2-2=1$ BIC and $1+1-2=0$, respectively. At the shifted pole the total and visible counts rise by one. The second step in the control thus adds no dark state.

With the leads restored, the eigenvalue of $\mathrm{Re}\,Z$ nearest zero crosses upward at equal shifts and turns back in the control [Fig.~\ref{fig:darkblind}(d)]. The other two stay negative. Finite resolution can make a narrow resonance mimic this reversal [Fig.~\ref{fig:bus}].

\begingroup\interlinepenalty=10000 \textit{From the dark spectrum to the bound states.}\enspace The linear data leave the physical site axes undetermined. Double occupation singles out those axes in the Kerr interaction. At large $|z|$ the first term sensitive to the interaction is
\begin{equation}\label{eq:moment8}
G(z)-G_0(z)=z^{-2}B^\dagger V B+O(z^{-3}).
\end{equation}
\endgroup Multiplying this coefficient by $W_2^\dagger B$ and its adjoint gives $W_2^\dagger V W_2$ without further samples. For one lead, emission from a doubly occupied site leaves one photon there, $W_2^\dagger|u_a u_a\rangle=(w^\dagger u_a)u_a$. Hence
\[
W_2^\dagger V W_2=\sum_a g_a|w^\dagger u_a|^2 |u_a\rangle\langle u_a|.
\]
Distinct nonzero eigenvalues fix the site axes and Kerr shifts [Sec.~\hyperref[sec:new1]{S1}]. Solving $HX=eX$ with $X\overline W=0$ then recovers the dark doublet in Fig.~\ref{fig:local} as a subspace with no preferred basis [Sec.~\hyperref[sec:new2]{S2}].

In Fig.~\ref{fig:equal} the eigenvalues coincide in pairs. The first moment fixes two planes. In each plane the next two moments fix the mixing weights and the cosine of the relative phase, leaving two conjugate choices distinguished by the loop sign [Fig.~\ref{fig:equal}(a)]. Up to site phases and relabeling, exactly four realizations share $(h,w,J)$ and the Kerr shifts. Their site axes differ but their boundary residues agree [Fig.~\ref{fig:equal}(b)]. At $\Delta/2$, $N_0=N_{\mathrm{vis}}=0$ and $I_{\mathrm B}$ rises from one to two. Equation~\eqref{eq:global} gives one BIC in each.

Different Hamiltonians can have the same scattering operator \cite{ekstein}. Distinct graphs can likewise share scattering data \cite{27,28}. Here reversing one loop sign rephases the double occupation of a mode orthogonal to the lead. The corresponding unitary $U$ satisfies $H^\prime=UHU^\dagger$ and $W_2^\dagger U=W_2^\dagger$. Extended by the identity outside the core, it preserves scattering at every open energy and split [Sec.~\hyperref[sec:new5]{S5}].

Reversing both signs takes $X$ to its complex conjugate. Changing $(+,+)$ to $(-,+)$ makes a previously vanishing $3\times3$ minor of $X$ nonzero, raising its rank from two to three [Sec.~\hyperref[sec:new5]{S5}]. No one-photon basis rotation can do this. Tracing out one photon gives $\rho^{(1)}=XX^\dagger/\mathrm{Tr}(XX^\dagger)$ with the same rank, the minimum number of occupied modes. Its eigenvalues give the natural occupations. The four realizations yield exactly two occupation spectra. The third occupation vanishes for equal signs and reaches $0.1503$ for opposite signs [Fig.~\ref{fig:equal}(c)].

\textit{Conclusion.}\enspace A bound pair changes how the scattering amplitude passes through zero. Single-photon phases reveal the signed crossings. Removing the lead response extends the count to the entire open band at fixed onsite Kerr interaction. For one lead, distinct nonzero contact-weighted shifts determine the dark subspace. In Fig.~\ref{fig:equal} four realizations share the same scattering data. Their relative loop signs decide whether the pair occupies two modes or three.

\par\smallskip\noindent\textit{Data Availability.}\enspace The numerical data and code supporting the results in this Letter and its Supplemental Material are publicly available on GitHub~\cite{data}.

\makeatletter
\let\auto@bib@innerbib\@empty
\makeatother

\clearpage
\onecolumngrid
\setcounter{equation}{0}
\renewcommand{\theequation}{S\arabic{equation}}
\renewcommand{\theHequation}{supp.\arabic{equation}}
\renewcommand{\thetable}{S\arabic{table}}
\setcounter{figure}{0}
\renewcommand{\thefigure}{S\arabic{figure}}
\renewcommand{\theHfigure}{supp.\arabic{figure}}
\begin{center}
{\large\bfseries Supplemental Material}\\[5pt]
{\large What Scattering Reveals about Two-Photon Bound States in the Continuum}\\[4pt]
Shuangteng Lei, Tianxin Li$^{*}$, and Wei Lu$^{\dagger}$\\[2pt]
{\small Corresponding authors: $^{*}$\href{mailto:txli@mail.sitp.ac.cn}{txli@mail.sitp.ac.cn} and $^{\dagger}$\href{mailto:luwei@mail.sitp.ac.cn}{luwei@mail.sitp.ac.cn}}
\end{center}

We derive the scattering representation in Sec.~S1 and the two counting laws in Secs.~S2 and S3. Section~S4 reconstructs unknown dark levels from synthetic scattering data. Section~S5 classifies the onsite realizations of Fig.~\ref{fig:equal} and examines how changing the interaction affects the dark spectrum. Section~S6 treats finite energy resolution. Section~S7 tests the cancellation condition in circuit models.

\section*{S1. Model and two-photon scattering}\label{sec:new1}

Let the one-particle space be the direct sum of a finite core $\mathbb C^n$ and $p$ semi-infinite chains. Each lead has zero onsite energy, hopping $J>0$ and endpoint $l=0$. The core Hamiltonian is $h=h^\dagger$; the columns of the $n\times p$ matrix $W$ couple the endpoints to the core. Write $H_{\mathrm{tot}}^{(1)}$ for the full one-particle Hamiltonian and $H_{\mathrm{tot},0}^{(2)}$ for the symmetric restriction of $H_{\mathrm{tot}}^{(1)}\otimes I+I\otimes H_{\mathrm{tot}}^{(1)}$. The interacting pair Hamiltonian is

\begin{equation}\label{eq:fullH}
H_{\mathrm{tot}}^{(2)}=H_{\mathrm{tot},0}^{(2)}+\iota V\iota^\dagger,\qquad H_0=\iota^\dagger H_{\mathrm{tot},0}^{(2)}\iota,\qquad H=H_0+V,
\end{equation}

where $\iota$ embeds the symmetric pair core by zero extension. Use the Frobenius inner product on symmetric matrices, with $|ii\rangle=e_i e_i^T$ and $|ij\rangle=(e_i e_j^T+e_j e_i^T)/\sqrt{2}$ for $i<j$. The bar denotes entrywise conjugation. The map $W_2^\dagger X=X\overline W$ gives the contact amplitude up to a constant. Let $\mathcal D=\ker W_2^\dagger$ and let the columns of $B$ form an orthonormal basis of $\mathcal D^\perp$. Then $P=BB^\dagger$ projects onto the boundary, and for $r=\mathrm{rank}\,W$ the boundary dimension is

\begin{equation}\label{eq:boundarydim}
b=N_2-(n-r)(n-r+1)/2,\qquad N_2=n(n+1)/2.
\end{equation}

The isolated boundary responses of the free and interacting pair are

\begin{equation}\label{eq:response}
G_0(z)=B^\dagger(z-H_0)^{-1}B,\qquad G(z)=B^\dagger(z-H)^{-1}B.
\end{equation}

A vector in $\mathcal D$ need not be stationary. For $X\in\mathcal D$, $H_{\mathrm{tot},0}^{(2)}\iota X=\iota H_0X$; hence $HX=eX$ is sufficient for a compact eigenstate. The energy-shell argument below proves necessity inside the open band. If $V=0$, such a vector cannot exist: $H_{\mathrm{tot}}^{(1)}$ has no point spectrum, so the product spectral measures of two independent photons assign zero mass to every line $x+y=e$. In particular every eigenspace of $H_0$ is fully visible at the boundary, including degenerate ones.

\textit{Calibration from single-photon scattering.}\enspace Fix the lead reference planes at $l=0$. For $x=2J\cos k$, $0<k<\pi$, an incident channel vector $u$ gives $f_l=e^{ikl}u+e^{-ikl}S_1(x)u$. The core amplitude $c$ and endpoint satisfy $(x-h)c=Wf_0$ and $xf_0=J f_1+W^\dagger c$. Eliminating $c$ gives

\begin{equation}\label{eq:endpoint}
m(x)=W^\dagger(x-h)^{-1}W=J\big(e^{-ik}I+e^{ik}S_1(x)\big)\big(I+S_1(x)\big)^{-1}.
\end{equation}

At regular $x$ the last inverse exists: $f_0=0$ would force $c=f_1=0$, hence $u=0$. Exact values on an open interval determine the rational function $m$. Its expansion at infinity gives $M_j=W^\dagger h^j W$. The block Gram matrix of the vectors $h^a W$ has blocks $M_{a+b}$. A nontrivial orthogonal complement of their span would contain an eigenvector of $h$ decoupled from every lead, contradicting the one-body assumption.

Consequently the Gram rank saturates at $n$. For two realizations with the same $m$, the correspondence $h^a W u\mapsto (h')^aW'u$ preserves all inner products and extends to a unitary intertwining both $h$ and $W$. Its symmetric tensor square transports $H_0$ and the boundary subspace together. It need not reveal which axes diagonalize the interaction. After choosing a frame, changing the orthonormal boundary basis conjugates both responses by the same unitary and leaves the count invariant.

Because adding an uncoupled level to $h$ and a zero row to $W$ leaves every value of $m$ unchanged, minimality is assumed rather than determined from $S_1$ alone. If the internal network is known, full row rank of $[W,hW,\ldots,h^{n-1}W]$ tests cyclicity. It excludes point states in the band and at its edges, where square summability forces all lead amplitudes to vanish. Outside the band one must also exclude zeros of $\det[z-h-\gamma(z)WW^\dagger]$ on the physical sheet. A sufficient condition is $\|h\|+\|W\|^2/J<2J$, since $|\gamma(z)|\le1/J$ there.

For the known semi-infinite leads, the core one-particle Green function is $[z-h-\gamma(z)WW^\dagger]^{-1}$, with $\gamma(z)=(z-\sqrt{z^2-4J^2})/(2J^2)$ on the branch $\gamma(z)\sim1/z$. Its algebraic continuation leaves only finitely many exceptional real points. The core spectral measure away from these points has a density; any remaining singular measure there would be atomic and is excluded. With energy normalization the incoming and outgoing core columns are

\begin{equation}\label{eq:waves}
u_+(x)=\frac{(x-h)^{-1}W[I+S_1(x)]}{\sqrt{2\pi\,2J\sin k}},\qquad u_-(x)=u_+(x)S_1(x)^\dagger.
\end{equation}

The second relation normalizes the outgoing amplitude to unity, thereby fixing the relative phase convention. At $x<y$ the pair column $\Psi_\pm(x,y;a,b)$ is the sum of $u_{\pm,a}(x)\otimes u_{\pm,b}(y)$ and the exchanged tensor, divided by $\sqrt{2}$. Integration over $x<y$ counts the unordered pair once.

\textit{Energy-shell completeness and compactness.}\enspace For any $E\in(-4J,4J)$, the regular splits $x<y=E-x$ with $|x|,|y|<2J$ contain an open interval. Let $\mathcal S_E$ span their pair columns for all channels. The spans for incoming and outgoing waves agree. We claim

\begin{equation}\label{eq:shell}
\mathcal S_E^\perp=(E-H_0)\mathcal D.
\end{equation}

A symmetric matrix $Y$ orthogonal to the columns satisfies a rational identity in $x$ after the invertible channel factors in Eq.~\eqref{eq:waves} are removed:

\begin{equation}\label{eq:rational_shell}
W^\dagger(x-h)^{-1}Y(E-x-h^T)^{-1}\overline W=0.
\end{equation}

To see what this implies even at coincident poles, form the block matrices

\begin{equation}\label{eq:blocks}
\mathcal H=\begin{pmatrix}h&Y\\0&E-h^T\end{pmatrix},\qquad U=\begin{pmatrix}0\\ \overline W\end{pmatrix},\qquad Z=\begin{pmatrix}W^\dagger&0\end{pmatrix}.
\end{equation}

Equation~\eqref{eq:rational_shell} gives $Z\mathcal H^\ell U=0$ for all $\ell\ge0$ by expansion at infinity. The span of $\mathcal H^\ell U$ projects onto the full lower block by cyclicity. It contains no nonzero vector $(v,0)$: otherwise $W^\dagger h^\ell v=0$ for every $\ell$. It must therefore be the graph $(Xv,v)$ of a linear map. Invariance, inclusion of $U$ and annihilation by $Z$ give

\begin{equation}\label{eq:graph}
hX+Y=X(E-h^T),\qquad X\overline W=0,\qquad W^\dagger X=0.
\end{equation}

Replacing $X$ with $(X+X^T)/2$ preserves all three relations because $Y=Y^T$. This proves the inclusion in $(E-H_0)\mathcal D$. Conversely $(E-H_{\mathrm{tot},0}^{(2)})\iota X=\iota(E-H_0)X$ for $X\in\mathcal D$, which has zero matrix element on the free shell. This proves Eq.~\eqref{eq:shell}. The map $(E-H_0)|_{\mathcal D}$ is injective by the absence of a free pair eigenstate. Hence $\dim\mathcal S_E=b$.

Now suppose $H_{\mathrm{tot}}^{(2)}\Phi=E\Phi$ with $\Phi$ square summable. Its core source $Y=V\iota^\dagger\Phi$ obeys $(E-H_{\mathrm{tot},0}^{(2)})\Phi=\iota Y$. In the free two-photon spectral representation, each source amplitude divided by $E-x-y$ must be square integrable. A continuous nonzero numerator at a regular split would give a divergent transverse integral. Thus $Y$ annihilates the shell. Equation~\eqref{eq:shell} gives $Y=(E-H_0)X$ with $X\in\mathcal D$. Subtracting $\iota X$ from $\Phi$ would leave a free eigenvector, so $\Phi=\iota X$; this argument requires only an open interval of regular splits rather than a finite Green function at $E$.

\textit{Free pair waves and connected amplitudes.}\enspace We retain the finite lead bandwidth in the single-particle propagator. For the open, noninteracting system define the core propagator $\mathcal G(z)=\iota^\dagger(z-H_{\mathrm{tot},0}^{(2)})^{-1}\iota$ and $\Sigma(z)=z-H_0-\mathcal G(z)^{-1}$. The calibrated free data determine

\begin{equation}\label{eq:convolution}
\mathcal G(z)=\sum_{a,b}\int_{-2J<x<y<2J}\frac{\Psi_+(x,y;a,b)\Psi_+(x,y;a,b)^\dagger}{z-x-y}\,dx\,dy.
\end{equation}

For $X\in\mathcal D$, the identity $\mathcal G(z)(z-H_0)X=X$ follows from zero extension. Thus $\Sigma(z)$ vanishes on $\mathcal D$; using $\Sigma(\overline z)^\dagger=\Sigma(z)$ also gives $\Sigma=P\Sigma P$. At regular real energies write $\mathcal G^\pm=\mathcal G(E\pm i0)$. In the next relation the integral runs over physical splits with $x<E-x$:

\begin{equation}\label{eq:density}
-\mathrm{Im}\,\mathcal G^+=\pi\sum_{a,b}\int\Psi_+(x,E-x;a,b)\Psi_+(x,E-x;a,b)^\dagger\,dx.
\end{equation}

A null vector of either finite $\mathcal G^\pm$ annihilates the shell and so equals $(E-H_0)X$ for $X\in\mathcal D$. Applying $\mathcal G^\pm$ gives $X=0$. Hence both matrices are invertible. By adjunction $\mathcal G^\pm B$ is orthogonal to $(E-H_0)\mathcal D$. Since both spaces have the requisite dimensions, the columns of $\mathcal G^\pm B$ span $\mathcal S_E$.

Choose arrays $U_\pm$ of pair columns spanning this space. The incoming and outgoing splits can be different. With the normalization of Eq.~\eqref{eq:waves}, the coefficient of $\delta(E_{\mathrm{out}}-E_{\mathrm{in}})$ in the connected amplitude is

\begin{equation}\label{eq:s2}
S_{2,c}=-2\pi i\,U_-^\dagger\mathcal T U_+,\qquad \mathcal T=V(I-\mathcal G^+V)^{-1}.
\end{equation}

Indeed, the scattering state projected onto the core solves $Y=U_++\mathcal G^+VY$; the outgoing transition matrix element is $U_-^\dagger VY$. All independent propagation is already in the free states. One must remove the symmetrized product of the single-photon scattering amplitudes before using Eq.~\eqref{eq:s2}. In the numerical tests the outgoing pair is never a permutation of the incoming pair, so that product has no support at the sampled points.

\textit{Independent transfer from double occupations.}\enspace Let $Q_0$ have columns $q_i=|ii\rangle$, and take $V=Q_0 G_d Q_0^\dagger$ with $G_d$ any Hermitian $n\times n$ matrix in a fixed but possibly unknown orthonormal site basis. Diagonal entries give onsite Kerr shifts. Off-diagonal entries transfer a pair between sites. We first prove that $B^\dagger(z-H_0)^{-1}Q_0$ has column rank $n$ at all but finitely many $z$.

Cyclicity guarantees a finite integer $\ell_i=\min\{\ell\ge0:W^\dagger h^\ell e_i\ne0\}$ for every site. The two one-particle actions in $H_0$ commute. Applying the contact map term by term gives

\begin{equation}\label{eq:binomial}
W_2^\dagger H_0^m q_i=\sum_{a=0}^m \binom{m}{a} h^a e_i\big(W^\dagger h^{m-a}e_i\big)^T.
\end{equation}

All terms vanish for $m<\ell_i$. At $m=\ell_i$ only $a=0$ survives. Consequently

\begin{equation}\label{eq:leadterm}
z^{\ell_i+1}W_2^\dagger(z-H_0)^{-1}q_i=e_i\big(W^\dagger h^{\ell_i}e_i\big)^T+O(z^{-1}).
\end{equation}

The limiting matrices have distinct nonzero rows and are therefore linearly independent even for a single lead. Column rescaling preserves rank for finite nonzero $z$, so at least one maximal minor is a nonzero rational function. Since $W_2^\dagger$ and $B^\dagger$ share the same kernel, the claimed boundary rank follows.

Write the nonzero spectral part of $G_d$ as $U C U^\dagger$, where $U^\dagger U=I_s$ and $C$ is invertible. Then $Q=Q_0 U$ gives $V=QCQ^\dagger$, and $T(z)=B^\dagger(z-H_0)^{-1}Q$ has generic rank $s$. The resolvent identity also yields

\begin{equation}\label{eq:transferL}
B^\dagger(z-H)^{-1}Q=T(z)[I_s-CQ^\dagger(z-H_0)^{-1}Q]^{-1}.
\end{equation}

The square factor tends to the identity at infinity, so the interacting transfer has the same generic rank. Zero interaction corresponds to $s=0$ and $H=H_0$. More generally, the subsequent argument requires only generic full column rank for the active support, so restricting the interaction to double occupations is sufficient.

\textit{First boundary moment for a single lead.}\enspace Let $W=w$ and use the Frobenius normalization above. The contact-compressed response is
\[
W_2^\dagger(z-H)^{-1}W_2=(W_2^\dagger B)G(z)(W_2^\dagger B)^\dagger .
\]
For onsite $V=H-H_0=\sum_a g_a |u_a u_a\rangle\langle u_a u_a|$ in an orthonormal physical site basis $\{u_a\}$, the coefficient of $z^{-2}$ in the difference from the free response is
\[
M_1=W_2^\dagger(H-H_0)W_2=\sum_a g_a |w^\dagger u_a|^2 P_a,\qquad P_a=|u_a\rangle\langle u_a|.
\]
Indeed, $W_2^\dagger|u_a u_a\rangle=(w^\dagger u_a)u_a$. Each simple nonzero weight $\kappa_a$ fixes $P_a$, and then $g_a=\kappa_a/(w^\dagger P_a w)$. If all $n$ weights are nonzero and distinct, this fixes $V$ in the calibrated basis. The moments are Laurent coefficients of the rational response after removing the leads and require no additional scattering samples.

\section*{S2. Counting dark states from phase-aligned scattering}\label{sec:new2}

\textit{Why each dark direction cancels one power.}\enspace Work in the lossless setting of Sec.~\hyperref[sec:new1]{S1}. At an interior energy $e$ assume that $\mathcal G^+(E)$ is finite and continuous in a neighborhood and that Eq.~\eqref{eq:density} holds there. A threshold requires a separate check. Poles of the isolated responses $G_0,G$ are allowed. Use real-analytic arrays $U_\pm(E)$ of regular pair columns. For $s=\mathrm{rank}\,V>0$ take the active factorization of Sec.~\hyperref[sec:new1]{S1}. Equation~\eqref{eq:s2} gives, at neighboring regular energies,

\begin{equation}\label{eq:lawlegs}
\Phi_\pm=U_\pm^\dagger Q,\qquad \mathcal M=C^{-1}-Q^\dagger \mathcal G^+Q,\qquad S_{2,c}=-2\pi i\,\Phi_-\mathcal M^{-1}\Phi_+^\dagger.
\end{equation}

Require both $\Phi_\pm$ to have column rank $s$ at generic nearby energies. This follows for complete arrays and double-occupation interactions: by Eq.~\eqref{eq:shell}, away from the spectrum of $H_0$, $\Phi_\pm z=0$ is equivalent to $B^\dagger(E-H_0)^{-1}Qz=0$, and Sec.~\hyperref[sec:new1]{S1} applies. One cannot simply replace $s$ by a smaller observed rank if this condition fails.

If $\mathcal M(e)z=0$, its imaginary part forces $Qz\in\ker[-\mathrm{Im}\,\mathcal G^+(e)]=(e-H_0)\mathcal D$. Write $Qz=(e-H_0)X$ with $X\in\mathcal D$. Since $\mathcal G^\pm(E)(E-H_0)X=X$, one has $z=CQ^\dagger X$ and $HX=eX$. Conversely every such $X$ gives $z_X=CQ^\dagger X$ in both the right and left kernels. This map is injective because there is no free dark state. The same argument for $\mathcal M^\dagger$ identifies the common kernel $\mathcal K$ with the $N_{\mathrm{BIC}}(e)$ dark pairs.

The vector $z_X$ is denoted by $v$ in the Letter. For two such vectors put $\delta=E-e$ and use the same free identities on the right and left. Suppressing the argument $E$ gives

\begin{equation}\label{eq:lawgram}
\mathcal M z_X=\delta Q^\dagger \mathcal G^+X,\qquad z_Y^\dagger\mathcal M=\delta Y^\dagger \mathcal G^+Q,\qquad z_Y^\dagger\mathcal M z_X=\delta\langle Y,X\rangle-\delta^2\langle Y,\mathcal G^+X\rangle.
\end{equation}

Here the core states are written as column vectors. The complementary block on $\mathcal K^\perp$ is invertible at $e$ and both mixed blocks are $O(\delta)$. The Schur complement on $\mathcal K$ thus starts with $\delta$ times a positive definite Gram matrix, so $|\det\mathcal M|\sim c|\delta|^{N_{\mathrm{BIC}}(e)}$ with $c>0$.

\textit{Order of a zero.}\enspace Let $a_\pm$ be the least vanishing order of an $s$-row minor of $\Phi_\pm$. Since $\Phi_\pm(e)$ annihilate $\mathcal K$, at least $N_{\mathrm{BIC}}(e)$ columns vanish in an adapted basis. Removing isometries in Eq.~\eqref{eq:lawlegs} and summing squared minors gives

\begin{equation}\label{eq:laworder}
\Pi_s=\prod_{j=1}^{s}\sigma_j(S_{2,c})=(2\pi)^s\frac{\sqrt{\det(\Phi_-^\dagger \Phi_-)\det(\Phi_+^\dagger \Phi_+)}}{|\det\mathcal M|}\sim c'|\delta|^m,\qquad m=a_-+a_+-N_{\mathrm{BIC}}(e).
\end{equation}

If both arrays span $\mathcal S_E$ even at $e$, one can select $b$ independent columns on each side locally and express either array analytically through the other. Each maximal minor is then an analytic combination of those on the other side, giving $a_-=a_+=a\ge N_{\mathrm{BIC}}(e)$ even for different splits. It follows that $m\ge N_{\mathrm{BIC}}(e)$ with the same parity: a simple zero implies one dark pair, whereas a quadratic zero allows either zero or two. This parity relation governs the singular-value product $\Pi_s$ rather than individual singular values.

Incomplete access can spoil parity. Set $J=2$, $h_{11}=0$, $h_{12}=h_{21}=h_{22}=1/2$, $w=(1,1)^T/2$, $g=(1,0)$. At $e=-1$ there is no level since $H\ge 2\lambda_{\min}(h)I>-I$. The first component of $\mathrm{adj}(xI-h)w$ is $x/2$. For lower input and output energies $-1$ and $-2$, only the input partner $E+1$ passes through zero. This single amplitude has a simple zero despite $N_{\mathrm{BIC}}=0$.

\textit{A signed count in the port basis.}\enspace Choose $b$ independent pair columns per side. The single-photon realization of Sec.~\hyperref[sec:new1]{S1} gives the registration $U_-R=U_+$, since its unknown common unitary acts on both arrays by the same symmetric square. Thus $R=U_-^{+}U_+$, where the superscript denotes the Moore--Penrose inverse. Disjoint unordered splits avoid independent propagation. For matched splits with all channel pairs one may instead take the unitary blocks $S_1(x)\otimes S_1(E-x)$, including for redundant arrays. The independent term must then be subtracted as a distribution, or integrated in the same modes as the signal.

Use the Hermitian parts $\mathrm{Re}\,Z=(Z+Z^\dagger)/2$, $\mathrm{Im}\,Z=(Z-Z^\dagger)/(2i)$. The registered matrix and its Hermitian projection at real $t$ obey

\begin{equation}\label{eq:lawreg}
Z=\frac{R^\dagger S_{2,c}}{-2\pi i}=\Phi_+\mathcal M^{-1}\Phi_+^\dagger,\qquad P_t=\mathrm{Re}\,Z-t\,\mathrm{Im}\,Z=Y(\mathrm{Re}\,\mathcal M+t\,\mathrm{Im}\,\mathcal M)Y^\dagger,\qquad Y=\Phi_+(\mathcal M^{-1})^\dagger.
\end{equation}

Here $P_t$ abbreviates the Hermitian projection in Eq.~\eqref{eq:localnum}. Since $Y$ has full column rank off the exceptional points, $I_t=n_+(P_t)$ counts the positive eigenvalues of the middle factor. At $e$, restrict that factor to $\mathcal K^\perp$. Its determinant is a polynomial in $t$ of degree at most $s-N_{\mathrm{BIC}}(e)$, nonzero at $t=i$ because it then equals $\det(\mathcal M|_{\mathcal K^\perp})$. For every real $t$ outside its roots the complementary inertia is locally constant. By Eq.~\eqref{eq:lawgram} the Schur complement crosses from negative to positive in all $N_{\mathrm{BIC}}(e)$ directions. Thus for any $2s+1$ distinct real $t$ a strict majority gives a right-minus-left jump of $N_{\mathrm{BIC}}(e)$ for all sufficiently small positive offsets. This proves Eq.~\eqref{eq:localjump}. Using $2b+1$ avoids knowing $s$. All projections use the same complex data.

\textit{Two quadratic zeros in one network.}\enspace For Fig.~\ref{fig:local}, use $\Delta=1$, $J=2$, $h=\mathrm{diag}(-11,-3,5,13)/4$, $w_i=1/2$, and $g=(6,2,-2,-6)$. The contact is cyclic and $\|h\|+\|w\|^2/J=3.75<4$. Neither energy is an edge sum. At $-3/2$ only $|13\rangle$ occurs and it radiates. At $1/2$ the four double occupations and $|14\rangle,|23\rangle$ have contact rank four, leaving the dark pairs $|D_{14}\rangle,|D_{23}\rangle$ defined as in Eq.~\eqref{eq:pair}.

Use lower energies $(-3.30,-2.55,-1.80,-1.05)$ in and $(-3.10,-2.35,-1.60,-0.90)$ out. The four polynomials in $\mathrm{adj}(xI-h)w$ form a basis up to degree three by evaluation at $h_i$. In the monomial basis the diagonal pair entries are proportional to $1,u,u^2,u^3$, $u=x(E-x)$, proving full shell rank. In the site basis the active entries are instead proportional to $[u-h_i(E-h_i)]^{-1}$ up to nonzero row and column factors. The Cauchy determinant contains one factor $E-h_i-h_j$ per active pair $i<j$, with no vanishing denominator here. The collisions are $(13)$ at $-3/2$ and $(14),(23)$ at $1/2$. Thus $m=2(1)-0=2(2)-2=2$.

The single-photon rational function has degrees $(3,4)$. We used eight reflection samples at $x/\Delta=-3.65$, $-2.90$, $-2.05$, $-0.87$, $0.16$, $1.31$, $2.52$, and $3.58$. For each energy we computed a $4\times4$ connected block from Eq.~\eqref{eq:lawlegs}. Increasing the quadrature order per subinterval from 320 to 480 changed $\Pi_4$ by less than $10^{-7}$ in relative terms. At offsets $\pm10^{-4}$ all nine projections $t=-4,\ldots,4$ gave jumps zero and two, respectively. As a rank check, changing only $g$ to $(4,0,-4,0)$ gives $s=2$. At $-3/2$ the states $(11,22,33,13)$ have contact rank three, so $N_{\mathrm{BIC}}=1$. Only the active pair $(13)$ collides, giving $m=1$ for $\Pi_2$ and a jump of one in all nine projections.

In site order take $Q$ to be the four double occupations. At $-3/2$ the two coupling matrices have common kernel spanned by $z=(1,0,-1,0)^T$. Since $Qz=(e-H_0)(e_1-e_3)(e_1-e_3)^T/4$, one has $\mathcal M z=C^{-1}z-(1,0,1,0)^T/4$. The compression of $\mathcal M^{-1}$ to $z^\perp$ has a kernel precisely when $\mathcal M z\in z^\perp$, then spanned by $\mathcal M z$. In Fig.~\ref{fig:local}, $z^\dagger\mathcal M z=-1/3$; the connected rank is three, so only $\sigma_4$ vanishes, quadratically. At $1/2$ both coupling kernels equal $\mathcal K$. They suppress the inverse pole on both sides, leaving rank two from the invertible complementary block. Changing only $g$ to $(3,2,-3,-6)$ also gives rank two at $-3/2$: only the bright $|13\rangle$ remains there, but $\mathcal M z=(1,0,1,0)^T/12$. In both rank-two cases the continued matrix varies by $O(|\delta|)$ and $\Pi_4$ has order two, so both $\sigma_3$ and $\sigma_4$ vanish linearly. Even their individual orders need not determine $N_{\mathrm{BIC}}$.

\textit{Recovering the full dark doublet of Fig.~\ref{fig:local}.}\enspace The four nonzero weights of the first moment are distinct. In the site basis they are $(3/2,1/2,-1/2,-3/2)\Delta^3$. Section~\hyperref[sec:new1]{S1} therefore fixes the axes and $V$, and hence $H$, in the common single-photon calibration. At $e=\Delta/2$ the core eigenspace consists of the four double occupations, $|14\rangle$, and $|23\rangle$. The images of the four double occupations already span the four-dimensional contact output, so $W_2^\dagger$ has rank four on this eigenspace. Its kernel there is the two-dimensional dark subspace spanned by the states in Eq.~\eqref{eq:pair} for $ij=14,23$. The data fix this subspace without selecting a basis in it.

\section*{S3. Reconstruction of the dark spectrum}\label{sec:new3}

\textit{Removing the leads.}\enspace The networks R and S in Sec.~\hyperref[sec:new5]{S5} share $\mathrm{tr}\,G$ but differ in $G$.

Solve $U_\pm C_\pm=\mathcal G^\pm B$ using only calibrated quantities. Because $(\mathcal G^-)^\dagger=\mathcal G^+$, the projected dressed resolvent and the isolated response are, in order,

\begin{equation}\label{eq:invert1}
G_{\mathrm{op}}=B^\dagger \mathcal G^+ B+\frac{C_-^\dagger S_{2,c}C_+}{-2\pi i}=B^\dagger(E-H-\Sigma^+)^{-1}B,
\end{equation}

\begin{equation}\label{eq:invert2}
G(E)=(\mathbf 1_b+G_{\mathrm{op}}\Sigma_B)^{-1}G_{\mathrm{op}},\qquad \Sigma_B=B^\dagger\Sigma^+ B.
\end{equation}

The first equality uses $\mathcal G^++\mathcal G^+\mathcal T \mathcal G^+$, while the second follows from $G_{\mathrm{op}}=G+G_{\mathrm{op}}\Sigma_B G$ and does not require $G$ itself to be invertible. At a regular energy $E$, $b$ independent splits with channel labels on each side and their $b^2$ complex cross amplitudes suffice, and redundant columns are also allowed.

Without an order bound one may use an open interval of regular energies. Such intervals exist because the one-body densities are algebraic away from finitely many thresholds, and their convolutions are real analytic away from the corresponding sums. A determinant that vanished throughout an interval of continuous boundary values would vanish by analytic reflection in the upper half-plane, contradicting the large-$z$ limit of $I-\mathcal GV$. Although $S_{2,c}$ itself is nonrational due to the lead branch cuts, the isolated core response $G$ is rational, so agreement on any regular open interval fixes it globally. With a known order bound, a finite grid suffices, as shown below.

\textit{Derivation of Eq.~\eqref{eq:global}.}\enspace Within the open band each dark core eigenstate is a BIC. Let $I_{\mathrm B}(x)$ count negative eigenvalues of $G_0(x)-G(x)$ at regular $x$. If $N_0$ is the free multiplicity and $N_{\mathrm{vis}}$ the residue rank of $G$ (zero off its poles), then

\begin{equation}\label{eq:count}
N_{\mathrm{BIC}}(e)=N_0(e)+I_{\mathrm B}(e^+)-I_{\mathrm B}(e^-)-N_{\mathrm{vis}}(e).
\end{equation}

Single photons supply the reference count $N_0$, while the jump in $I_{\mathrm B}$ across $e$ gives the change in multiplicity induced by the interaction. Their sum counts every interacting state at $e$, and subtracting the visible rank leaves the dark multiplicity, even at a bright--dark coincidence. Where both responses are regular, the jump alone gives $N_{\mathrm{BIC}}(e)$.

Here $I_{\mathrm B}$ tracks the negative inertia of the free-minus-interacting core response, whereas $I_t$ in Eq.~\eqref{eq:localnum} counts positive eigenvalues of the phase-aligned scattering projection.

For real $x$ away from the isolated eigenvalues and exceptional minors, put $R_0=(x-H_0)^{-1}$ and $M=C^{-1}-Q^\dagger R_0 Q$. The matrix $M$ is invertible by the determinant identity $\det(x-H)=\det(x-H_0)\det(C)\det(M)$. The update formula gives $G_0-G=-TM^{-1}T^\dagger$. Complete the columns of $T$ to a square invertible matrix. Congruence then relates $G_0-G$ to $(-M^{-1})\oplus 0$. Even when the boundary dimension exceeds $s$, the null block carries no sign. Therefore $I_{\mathrm B}(x)=n_+(M)$.

Block elimination by congruence preserves inertia. Eliminating each diagonal block in turn gives two expressions for the positive inertia of the same Hermitian matrix. Because $n_+(x-H)$ counts eigenvalues of $H$ strictly below $x$, we denote these cumulative counts for $H_0,H$ by $\mathcal C_0,\mathcal C_H$ and obtain

\begin{equation}\label{eq:schur}
\mathcal C_0(x)+n_+(M)=n_+\begin{pmatrix}x-H_0&Q\\Q^\dagger&C^{-1}\end{pmatrix}=\mathcal C_H(x)+n_+(C).
\end{equation}

This count concerns all eigenvalues of the isolated interacting core. If $\Pi_e$ is the orthogonal spectral projection of $H$ at $e$, the observed residue is $B^\dagger\Pi_e B$. Its rank is the rank of $B^\dagger$ on that eigenspace. Thus

\begin{equation}\label{eq:residue}
N_{\mathrm{vis}}(e)=\mathrm{rank}\big(B^\dagger\Pi_e B\big),\qquad N_{\mathrm{BIC}}(e)=\dim\ker(H-e)-N_{\mathrm{vis}}(e).
\end{equation}

Taking the right-minus-left jump of Eq.~\eqref{eq:schur} and applying Eq.~\eqref{eq:residue} proves Eq.~\eqref{eq:count}, with the same sign for attractive and repulsive shifts. Rank loss of $T$ exactly at $e$ poses no problem because both limits are taken at neighboring regular points, and a rank loss away from isolated levels produces no net jump.

For direct reconstruction choose a regular reference $a$ to the left of the desired interval. Set $\mathcal C_{\mathrm{vis}}(x)=\sum_{e<x}N_{\mathrm{vis}}(e)$. Let $\mathcal C_{\mathrm{dark}}$ count all dark levels below its argument with multiplicity. The difference of the cumulative dark counts at regular endpoints is

\begin{equation}\label{eq:cum}
\mathcal C_{\mathrm{dark}}(x)-\mathcal C_{\mathrm{dark}}(a)=\left[\mathcal C_0-\mathcal C_{\mathrm{vis}}+I_{\mathrm B}\right]_a^x.
\end{equation}

Here $[f]_a^x=f(x)-f(a)$. In exact arithmetic the candidates for steps form a finite set: poles of the responses and zeros of a nonzero maximal minor of their difference after clearing denominators. If the difference vanishes identically, full transfer rank forces $s=0$. One-sided evaluation on the complementary intervals removes spurious candidates. This gives an algebraic reconstruction independent of a mesh. Restricting the resulting levels to the open pair band $(-4J,4J)$ identifies the embedded BICs.

\textit{Uniqueness from finitely many exact samples.}\enspace Consider two admissible networks satisfying Sec.~\hyperref[sec:new1]{S1} with identical known leads, common external phase, channel and flux conventions, and at most $n_{\max}$ core modes. In either network the interaction acts within the span of the double occupations of some orthonormal site basis. The bases need not be known or equal. Assume that the following data coincide exactly.

(i) The full $S_1(x)$ at $2n_{\max}$ distinct one-particle energies strictly inside the band, regular for both networks in Eq.~\eqref{eq:endpoint}. This first stage fixes a common linear realization, its dimension $n$, the free pair matrix $H_0$, and a common orthonormal boundary frame $B$ of dimension $b$.

(ii) At $2(N_2-b)+1$ distinct total energies in $(-4J,4J)$, the $b^2$ complex connected amplitudes between two sets of $b$ regular pair columns coincide. More precisely, each of $U_+$ and $U_-$ must have rank $b$; the input and output partitions are disjoint up to permutation. The same external columns are used for both networks. The boundary values $\mathcal G^\pm$ must exist and be finite, and the inversions in Eqs.~\eqref{eq:invert1} and \eqref{eq:invert2} must be regular for both networks. Require finite, invertible $G$ at these nodes. A sufficient choice avoids the spectra of $H$ and its interior block $H_{\perp\perp}$ in both networks.

Then the dark energies and their multiplicities in the open pair band agree. Here $n_{\perp}=N_2-b$ denotes the dimension of the contact kernel (as opposed to the level multiplicity $N_{\mathrm{BIC}}(e)$), establishing pairwise identifiability within this admissible class.

To prove this in two stages, first note that by Eq.~\eqref{eq:endpoint} the single-photon samples fix $m(x)$ at the first set of nodes. Each entry for either network of size $n_i$ has a numerator of degree at most $n_i-1$ over $\det(xI-h_i)$ of degree $n_i$. Cross multiplying the difference gives a polynomial of degree at most $2n_{\max}-1$ vanishing at $2n_{\max}$ distinct points, so the rational matrices agree identically.

Section~\hyperref[sec:new1]{S1} then identifies the two model spaces unitarily. In particular the number of distinct poles of $m$ need not equal $n$ for several leads; the Gram rank, or the sum of residue ranks, gives $n$. Both $r=\mathrm{rank}\,W$ and $b$ in Eq.~\eqref{eq:boundarydim} follow. The symmetric square of the unitary identifies the boundary and interior decompositions, whether or not the interaction is diagonal in this common basis. The calibrated reference supplies $\mathcal G^\pm$ and the channel columns without more scattering samples.

In the second stage, with $B$ fixed, let $B_\perp$ embed an orthonormal basis of $\mathcal D$ and write $H_{XY}=X^\dagger H Y$ for $X,Y\in\{B,B_\perp\}$. The common external data in (ii) first determine equal $G$ at each node by Eqs.~\eqref{eq:invert1} and \eqref{eq:invert2}. In block subscripts $\perp$ denotes $B_\perp$. For $z$ outside the spectra of $H$ and $H_{\perp\perp}$, eliminating the interior gives

\begin{equation}\label{eq:reduced}
z\mathbf 1_b-G(z)^{-1}=H_{BB}+H_{B\perp}(zI_{n_{\perp}}-H_{\perp\perp})^{-1}H_{\perp B}.
\end{equation}

The same block factorization gives the determinant identity

\begin{equation}\label{eq:minorF}
\det G(z)=\frac{\det(zI_{n_{\perp}}-H_{\perp\perp})}{\det(zI_{N_2}-H)}.
\end{equation}

Let $F(z)$ denote the left side of Eq.~\eqref{eq:reduced}. Each entry has the form $a(z)/c(z)$ where $c(z)=\det(zI_{n_{\perp}}-H_{\perp\perp})$. The constant $H_{BB}$ contributes degree at most $n_{\perp}$ to $a$, and the adjugate in the second term contributes at most $n_{\perp}-1$. For $n_{\perp}=0$ the second term is absent. Reduce any removable factors before comparing finite values. For each pair of corresponding entries,

\begin{equation}\label{eq:crossbound}
\deg(a_1 c_2-a_2 c_1)\le 2n_{\perp}.
\end{equation}

The $2n_{\perp}+1$ zeros force equality of $F$ everywhere as a rational matrix. Inverting $z\mathbf 1_b-F(z)$ near infinity and continuing gives a unique $G$. Its residues give the ranks $N_{\mathrm{vis}}$; the reference gives $N_0$. The finite candidate set following Eq.~\eqref{eq:cum} and the one-sided signs of $G_0-G$ then give Eq.~\eqref{eq:count} even at a bright--dark coincidence or at an energy regular for both responses. Section~\hyperref[sec:new1]{S1} makes this count exhaustive in the open band.

Eligible nodes exist in general position for any fixed pair of admissible models. On a common regular interval, avoiding the finite isolated spectra leaves open subintervals. At any such energy the span in Sec.~\hyperref[sec:new1]{S1} still has dimension $b$ if finitely many splits are deleted: a rational identity on the remaining open set is unchanged. Choosing independent incoming columns, excluding their unordered splits, and then choosing independent outgoing columns yields nonpermutation data in general position.

\section*{S4. Numerical reconstruction from scattering data}\label{sec:new4}

\textit{Three-mode network with a bright--dark coincidence.}\enspace In Fig.~\ref{fig:darkblind} and the packet calculation of Fig.~\ref{fig:bus}, only three sites interact, and the bound pair at equal shifts has zero amplitude everywhere on the linear lead. In units of $\Delta$ we set $J=3/2$, $w=(1,1,2)^T/4$, $g_2=g_3=-1$ and use

\begin{equation}\label{eq:busmatrix}
h=\frac{1}{700}\begin{pmatrix}669&300&0\\300&-131&0\\0&0&469\end{pmatrix},\qquad X=\begin{pmatrix}-6&4&1\\4&2&-3\\1&-3&1\end{pmatrix},\qquad E_\star=17/50.
\end{equation}

Here $\det[w,hw,h^2w]=3/196$ and $2JI\pm h-ww^T/J$ are positive definite. Cyclicity together with the monotone exterior resolvent equation excludes single-photon bound states. At $g_1=-1$ we have $hX+Xh-\mathrm{diag}(X_{ii})=E_\star X$ and $Xw=0$. Thus $X/\sqrt{93}$ is a normalized compact pair. Split $X=X_1+X_2+X_3$ by retaining, respectively, the upper $2\times2$ block, the symmetric entries $13,23$, and the entry $33$. Each piece separately solves the same pair eigenproblem. The three contact amplitudes $2X_1w$, $2X_2w$, and $2X_3w$---representing the state of the remaining photon in the core---are $(-1,3,0)^T$, $(1,-3,-1)^T$, and $(0,0,1)^T$; their sum vanishes while any two are linearly independent.

At $g_1=-1$ the multiplicity at $E_\star$ is three. For $g_1=-0.8,-1.2,-0.98,-1.001,-0.999$ it is two, with $X_2,X_3$ unchanged. The residue rank is two throughout. Exact rational elimination gives ranks five and six, respectively, for the stacked maps $Y\mapsto W_2^\dagger H^jY$, $0\le j\le5$. None of the five controls has a dark level elsewhere. For real couplings to every site and strictly same-sign Kerr shifts, multiplying the dark equation on both sides by $w$ gives $\sum_i g_i w_i^2 X_{ii}=0$. Two sites would force $X$ to be proportional to the square of the single real direction orthogonal to $w$, contradicting this identity.

For each of the two settings in Fig.~\ref{fig:darkblind}(c) and four additional controls, we perform a blind inversion using only the known lead hopping $J=1.5$ and the sampled reflections and connected kernels on their energy and partition grids, without supplying the site basis, mode count, Kerr shifts, or a candidate energy. For the reflection data we solve the endpoint equations in Sec.~\hyperref[sec:new1]{S1} directly with incident amplitude one. The fit grid is $x_l=2J\cos[\pi(l+0.37)/24]$, $0\le l<24$, and nine test points replace $0.37,24$ with $0.68,9$. Equation~\eqref{eq:endpoint} converts the sampled amplitudes to $m(x)$. With $z=x/(2J)$ we fit $m/(2J)=p(z)/q(z)$ in order of increasing degree, with monic $q$ of degree $n$ and $\deg p<n$. We solve the linear cross-multiplied equations using row weights $[1+|m/(2J)|^2]^{-1/2}$, accepting the first full-rank fit with relative residual below $10^{-11}$.

For a real simple root $z_i$ the recovered coordinates are $h_{ii}=2Jz_i$ and $w_i=\sqrt{(2J)^2p(z_i)/q'(z_i)}$, with all residues positive. This rational fit recovers a diagonal realization unitarily equivalent to the underlying core basis, providing a numerical counterpart to the degree-bounded uniqueness result of Sec.~\hyperref[sec:new3]{S3}. The 24 sampled reflections yield three poles at $-0.33,0.67,1.09857143$ with weights $0.025,0.25,0.1$, and nine further reflections test the reference. A common rotation of the two pair responses leaves the inertia unchanged.

The two-photon fit and test energies, in that order, are

\begin{equation}\label{eq:grids}
\begin{aligned}E_{\mathrm{fit}}={}&(-3.31,-2.21,-1.92,-1.47,-0.92,-0.61,-0.28,0.13,\\ &\phantom{(}0.31,0.72,1.14,1.56,2.12,2.61,3.56,4.32),\\E_{\mathrm{test}}={}&(-3.52,-1.82,-0.48,0.21,0.91,1.67,3.78).\end{aligned}
\end{equation}

At each $E$, write $a=\max(-2J,E-2J)$ and $b'=\min(2J,E+2J)$. The lower photon energy is $a+(b'-a)t$, with seven equally spaced $t$ from $0.09$ to $0.43$ on input and from $0.11$ to $0.45$ on output. The remaining energy is $E-x$. The grids are disjoint, and every lower energy is below $E/2$. We compute the two-particle transition with endpoint-normalized waves, including the two factors of $\sqrt{2}$ from symmetrization.

For real one-lead models the inversion uses the core wave $\sqrt{-\mathrm{Im}\,\gamma(x+i0)/\pi}\,[x-h-\gamma(x+i0)ww^T]^{-1}w$. Relative to this wave, Eq.~\eqref{eq:waves} includes the incoming factor $i e^{-ik}$; the outgoing bra has the same factor by time reversal. The normalized connected kernel therefore differs from the unsymmetrized-leg convention used in the inversion by the known factor

\begin{equation}\label{eq:norm}
-4\pi i\,\exp[-i(k_1+k_2+k_3+k_4)].
\end{equation}

To map the scattering kernels to the core spectrum, we evaluate the free-pair convolution by a sine substitution and Gauss--Legendre integration on each subinterval split at band edges and core poles of either photon (synthesis and inversion orders 480 and 320), use pseudoinverses for redundant columns in Eq.~\eqref{eq:invert1}, and project the recovered response onto real symmetric matrices in the real one-lead frame.

We split the 16 sampled energies alternately into left and right points. Write $F_x=G(x)$. For left samples $(x,F_x)$ and right samples $(y,F_y)$, form the Loewner and shifted Loewner matrices

\begin{equation}\label{eq:loewner}
\mathcal L_{xy}=\frac{F_x-F_y}{x-y},\qquad \mathcal L'_{xy}=\frac{xF_x-yF_y}{x-y}.
\end{equation}
Let $U,V$ be the left and right singular columns of $\mathcal L$ above $10^{-9}$ times its largest singular value. Let $Y$ stack the left responses vertically and $Y_{\rm R}$ concatenate the right responses horizontally. The fitted transfer function is

\begin{equation}\label{eq:realization}
\widehat G(z)=Y_{\rm R}V\big[U^\dagger(\mathcal L'-z\mathcal L)V\big]^{-1}U^\dagger Y.
\end{equation}
For each test energy $E$ we propagate $\widehat G(E)$ back through the known leads using $G_{\mathrm{op}}=(I-\widehat G\Sigma_B)^{-1}\widehat G$. Writing $U_\pm=\mathcal G^\pm B D_\pm$, the predicted kernel in the normalized convention is

\begin{equation}\label{eq:forward}
\widehat S_{2,c}=-2\pi i\,D_-^\dagger(G_{\mathrm{op}}-B^\dagger \mathcal G^+B)D_+.
\end{equation}

\begin{figure}[!htbp]
\centering\includegraphics[width=62mm]{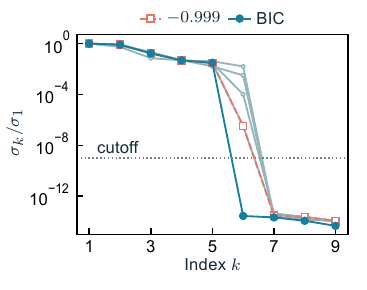}
\caption{\label{fig:loewner}Normalized singular values of the Loewner matrix for the six independently inverted settings. Gray curves denote the four controls not shown in Fig.~\ref{fig:darkblind}(c). The dotted line is the relative cutoff $10^{-9}$.}
\end{figure}

The 16 sampled kernels each provide 49 complex amplitudes. The resulting $24\times24$ Loewner matrix has numerical rank five at equal shifts and six in each control [Fig.~\ref{fig:loewner}]. We sum spectral projectors for roots grouped within $10^{-5}$ and count residue singular values above $10^{-6}$. The table gives the independent checks at the recovered rank-two pole.

\begin{center}
\begin{tabular}{@{}rccccc@{}}
\toprule
$g_1/\Delta$ & $\sigma_6/\sigma_1$ & Visible order & $I_{\mathrm B}^-\to I_{\mathrm B}^+$ & $N_{\mathrm{vis}}$ & $N_{\mathrm{BIC}}$\\
\midrule
$-1$ & $2.81\times10^{-14}$ &5&$0\to2$&2&1\\
$-0.8$ & $3.18\times10^{-3}$ &6&$0\to1$&2&0\\
$-1.2$ & $1.60\times10^{-2}$ &6&$1\to2$&2&0\\
$-0.98$ & $1.03\times10^{-4}$ &6&$0\to1$&2&0\\
$-1.001$ & $3.37\times10^{-7}$ &6&$1\to2$&2&0\\
$-0.999$ & $3.27\times10^{-7}$ &6&$0\to1$&2&0\\
\bottomrule
\end{tabular}
\end{center}

Starting below the spectrum at $-7J$, we add the cumulative free multiplicity to the change in $I_{\mathrm B}$ and subtract the visible ranks passed along the way [Eq.~\eqref{eq:cum}]. Verifying the baseline at $-8J$, scanning 2506 points from $-3.97J$ to $3.97J$, and bisecting each interval with a step 26 times locates the sole dark level at $0.3399999999774$ for equal shifts (no sampled total energy equals this level). The one-sided counts in Fig.~\ref{fig:darkblind}(c) agree at offsets $10^{-4},5\times10^{-5},10^{-5}$ from the common pole. For $g_1=-0.999$, the reconstructed count jumps again at $0.34049977$. Direct diagonalization places the corresponding visible pole at $0.3404997893$. Its unit residue rank cancels the jump in the dark count formula. Across all seven test kernels for each setting, the largest relative Frobenius error was $3.46\times10^{-12}$ (and $4.06\times10^{-12}$ with unchanged counts when increasing the synthesis order to 640).

For the local check in Fig.~\ref{fig:darkblind}(d), we take the last three incoming fractions of the seven-point grid, write $U=U_+$ for these columns, and solve $\mathcal G^\pm B D_\pm=U$ (both right-hand sides are incoming waves because $U_-R=U_+$). With the normalization of Eq.~\eqref{eq:forward}, the reconstructed matrix is
\begin{equation}
Z=D_-^\dagger(G_{\mathrm{op}}-B^\dagger \mathcal G^+B)D_+,\qquad
G_{\mathrm{op}}=(I-\widehat G\Sigma_B)^{-1}\widehat G .
\end{equation}
The phases of the incident legs can be removed by a diagonal unitary conjugation, and we include the bosonic factor $\sqrt{2}$ in each wave. Independently, we evaluate $U^\dagger\mathcal T U$ in the site basis using 480 quadrature nodes per subinterval. The inset samples $\delta=\pm k\,10^{-6}$ for $k=1,\ldots,200$ (with the center defined by continuity), and the full scan spans $-0.006\le\delta\le0.00030$, stopping below the additional visible pole. The largest absolute discrepancies in $\lambda_\star\Delta$ are below $10^{-8}$ in the inset and $4.28\times10^{-8}$ over the full window, while the other two eigenvalues stay negative.

\textit{Finite-precision inversion on the Fig.~\ref{fig:darkblind} grid.}\enspace We tested $g_1/\Delta=-1,-0.999,-0.8$ on 24 pairs of synthetic sweeps per setting and error scale. In each sweep we add independent circular complex Gaussian errors to the simulated complex amplitudes $S_1$ and $S_{2,c}$. Their rms is $\epsilon$ for $S_1$ of unit modulus and $\epsilon$ times the entry rms of each unperturbed connected kernel. We also draw independent real Gaussian phase offsets of rms $\epsilon$ radians, one for the $S_1$ trace and one for each input and output partition index of $S_{2,c}$, held fixed across energies within a sweep.

For each trial we fit the mean of its two sweeps. The complex $S_1$ fit selects a real reference with at most three modes; the same de-embedding and Loewner steps as above then take the connected kernels to the cumulative count. We set the relative singular-value cutoff to the larger of $10^{-9}$ and $3\|\mathcal L^{(1)}-\mathcal L^{(2)}\|_2/(2\|\mathcal L\|_2)$, with $\mathcal L^{(1,2)}$ from the separate sweeps and $\mathcal L$ from their mean data. We leave ambiguous ranks, nonphysical poles or residues, and inconsistent cumulative steps unassigned. On the nine unused reflection nodes and seven unused total energies we also require the prediction errors to lie within three times the sum of $\epsilon$ and half the discrepancy between the two sweep predictions, with numerical floors $10^{-9}$ for the reflection rms and $10^{-8}$ for the relative kernel norm.

\begin{center}
\small
\begin{tabular}{@{}rccccccc@{}}
\toprule
$g_1/\Delta$ & $\epsilon$ & Correct count & False positive & Unassigned & Median $\sigma_6/\sigma_1$ & Median cutoff & Median $|\widehat e-e|/\Delta$\\
\midrule
\(-1\) & \(10^{-10}\) & 13 & 0 & 11 & \(4.95\times10^{-9}\) & \(2.47\times10^{-8}\) & \(5.89\times10^{-10}\) \\
\(-1\) & \(10^{-8}\) & 10 & 0 & 14 & \(6.41\times10^{-7}\) & \(2.19\times10^{-6}\) & \(4.52\times10^{-8}\) \\
\(-1\) & \(10^{-6}\) & 6 & 0 & 18 & \(5.86\times10^{-5}\) & \(2.35\times10^{-4}\) & \(1.92\times10^{-6}\) \\
\(-0.999\) & \(10^{-10}\) & 6 & 0 & 18 & \(3.27\times10^{-7}\) & \(1.4\times10^{-8}\) & --- \\
\(-0.999\) & \(10^{-8}\) & 0 & 0 & 24 & \(7.72\times10^{-7}\) & \(1.69\times10^{-6}\) & --- \\
\(-0.999\) & \(10^{-6}\) & 0 & 0 & 24 & \(6.24\times10^{-5}\) & \(2.06\times10^{-4}\) & --- \\
\(-0.8\) & \(10^{-10}\) & 18 & 0 & 6 & \(3.18\times10^{-3}\) & \(1.78\times10^{-8}\) & --- \\
\(-0.8\) & \(10^{-8}\) & 5 & 0 & 19 & \(3.18\times10^{-3}\) & \(2.35\times10^{-6}\) & --- \\
\(-0.8\) & \(10^{-6}\) & 1 & 0 & 23 & \(3.18\times10^{-3}\) & \(1.45\times10^{-4}\) & --- \\
\bottomrule
\end{tabular}
\end{center}

All three noiseless counts agree with the exact models. At $\epsilon=10^{-8}$ the near-detuned control yields an initial visible order of five in 20 of 24 trials, but none of the 24 trials receives a count. Of the 144 noisy control trials, 30 gave the correct count of zero; the other 114 were unassigned. The largest energy error among the accepted true-dark trials is $2.64\times10^{-6}\Delta$.

\textit{A dark level away from visible poles.}\enspace In Models~I and II the candidate dark level lies away from poles of either boundary response. We use $J=2$, the grids specified above and
\begin{equation}\label{eq:cases}
h_{\mathrm{I}}=h_{\mathrm{II}}=\begin{pmatrix}0.43&1&1\\1&-0.69&0.126\\1&0.126&1.38\end{pmatrix},\quad w=\begin{pmatrix}0.5\\0\\0\end{pmatrix}.
\end{equation}

The Kerr shifts are $(0.71,2.07,-2.07)$ in Model~I and $(0.71,2.07,-1.87)$ in Model~II. The contact is cyclic and $2JI\pm h-ww^\dagger/J$ are positive definite, excluding interior and exterior single-photon eigenstates. The synthesis and inversion quadrature orders are 2401 and 2053. With a relative Loewner cutoff of $10^{-7}$ and an absolute residue cutoff of $10^{-6}$, the visible orders are five and six, and the maximum relative errors on seven test kernels are $1.10\times10^{-12}$ and $1.13\times10^{-12}$.

\begin{figure}[!htbp]
\centering\includegraphics[width=178mm]{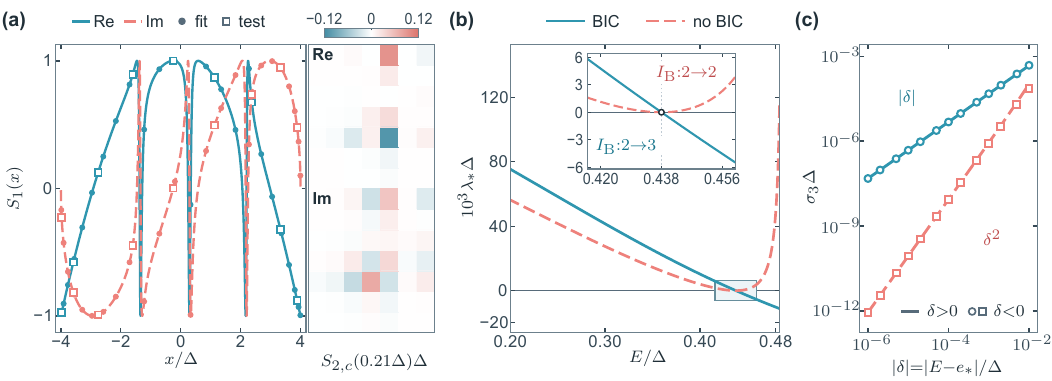}
\caption{\label{fig:regular}A regular dark energy in Models~I and II. (a) Single-photon reflection $S_1(x)$ (left; filled dots, open squares, and curves show fit samples, test samples, and the calibrated model) and the test $7\times7$ connected kernel $S_{2,c}(0.21\Delta)\,\Delta$ (right) of the three-mode BIC network (Model~I). Outgoing splits ($1$--$7$) run from bottom to top and incoming splits ($1$--$7$) from left to right. (b) Smallest-magnitude eigenvalue $\lambda_\ast$ of $G_0-G$. In Model~I, $\lambda_\ast$ crosses downward at $e_\ast=0.438\Delta$, raising the negative-eigenvalue count $I_{\mathrm B}=n_-(G_0-G)$ from two to three; the BIC-free control (Model~II) touches zero with $I_{\mathrm B}=2$. (c) Forward singular value $\sigma_3\Delta$ scaling as $|\delta|$ for Model~I and $\delta^2$ for Model~II, with $\delta=(E-e_\ast)/\Delta$. Lines and open symbols show positive and negative detunings, respectively.}
\end{figure}

For Model~I, taking $v=(0,1,-1)^T/\sqrt{2}$ and $X=vv^T$ gives $Xw=0$ and $HX=0.438X$ directly. The nearest free pole lies at $0.586366$ and the nearest visible pole of the fitted response lies at $1.247323$. Figure~\ref{fig:regular}(a) shows the test kernel at $0.21\Delta$.

The nearest fit sample is $0.128\Delta$ from $e_\ast=0.438\Delta$, where neither boundary response has a pole. In Model~I an eigenvalue of $G_0-G$ crosses zero and $I_{\mathrm B}$ rises from two to three, whereas in Model~II it touches zero and $I_{\mathrm B}$ stays at two [Fig.~\ref{fig:regular}(b)]. Equation~\eqref{eq:count} therefore yields a single BIC in Model~I and none in Model~II.

To verify the contrast in Fig.~\ref{fig:regular}(b) analytically in the physical site basis of Eq.~\eqref{eq:cases}, take $B=(11,12,13)$ and $Q=(11,22,33)$, with the normalized symmetric states understood. Put $e_\ast=h_{22}+h_{33}-2h_{23}=0.438$. The complementary minor of $x-H_0$ has rows $(12,13,23)$ and columns $(22,23,33)$. Its rows are $(-\sqrt{2},-1,0)$, $(0,-1,-\sqrt{2})$, and $(-\sqrt{2}h_{23},x-h_{22}-h_{33},-\sqrt{2}h_{23})$. The complementary-minor identity gives $\det T=2(x-e_\ast)/\det(x-H_0)$. The update and determinant identities in Sec.~\hyperref[sec:new3]{S3} yield

\begin{equation}\label{eq:zeroorder}
\det(G_0-G)=\frac{-4\det(C)(x-e_\ast)^2}{\det(x-H_0)\det(x-H)}.
\end{equation}

In Model~I the simple eigenvalue of $H$ at $e_\ast$ cancels one power, whereas in Model~II both powers remain, with neither boundary response having a pole there. For both models, the first two leading principal minors of $G_0-G$ at $e_\ast$ are $-0.753866$ and $0.626466$ to the digits shown; their signs and Eq.~\eqref{eq:zeroorder} establish rank two with two negative eigenvalues. One may evaluate $G$ in Model~I after shifting the eigenvalue of $X$ by one energy unit, since its boundary projection vanishes identically.

The entry and exit arrays have full rank at $e_\ast$ in this example, so the zero of the response difference also appears at the ports. Evaluating Eq.~\eqref{eq:s2} directly on the seven partitions, the two nonzero singular values at the center are $0.19536$ and $0.009566$ in units of $\Delta^{-1}$. Between $|\delta|=10^{-6}$ and $10^{-5}$ the left and right log slopes of $\sigma_3$ are $(1.000005,0.999995)$ for Model~I and $(1.999929,2.000071)$ for Model~II [Fig.~\ref{fig:regular}(c)].

\textit{Five modes at the sufficient sample count.}\enspace With one nonzero port $b=n$. The sufficient numbers of total energies for $n=3,4,5$ are $7,13,21$. We take $h=\mathrm{diag}(-2,-1,0,1,2)$, $w=(1,1,1,1,1)^T/\sqrt{5}$, $g=(2,1,-2,1,-1)$, and $J=2$. Every simple eigenmode of $h$ overlaps the lead. The exterior norm bound $\|h\|+\|w\|^2/J=2.5<4$ and the nondecaying lead solutions at the edges exclude one-body point spectrum. Both dark energies are inside $(-8,8)$. We use $n_{\max}=5$, ten single-photon sampled energies (replacing 24 by 10 in the reflection grid), and the 16 sampled totals of Eq.~\eqref{eq:grids} augmented by $-2.69,-1.25,0.86,1.79,2.79$ in sorted order. At each total we used five equally spaced inputs and five equally spaced outputs with the same split endpoints as in the three-mode example, supplying 525 complex input amplitudes, alongside nine reflection points and seven disjoint total energies reserved for testing.

The one-body energies $-2,-1,0,1,2$ miss all reflection nodes: for rational $s$, $2\cos(\pi s)$ is an algebraic integer. If $4\cos(\pi s)$ were one of these energies, $s$ in $(0,1)$ would be $1/3,1/2$ or $2/3$. None occurs. All pair totals are nonintegers, avoiding both the sums of band edges and the integer spectrum of $H$.

After removing nonzero row and column factors, the pair arrays on the double occupations have entries $1/[(x-h_i)(E-x-h_i)]$, $h_i=h_{ii}$. These are Cauchy matrices on the two disjoint lists $x(E-x)$ and $h_i(E-h_i)$. Each list has distinct entries since $x<E/2$, the $h_i$ are distinct and $E$ is nonintegral. Exact rational elimination confirmed nonzero determinants for both arrays and for $10W_2^\dagger(E-H)^{-1}W_2$ at all 28 totals. Since $W_2^\dagger B$ is invertible for one lead, the last test implies nonsingular $G$.

The finite free boundary values are regular here. To see why $I-\mathcal G^+V$ is invertible, suppose $u=\mathcal G^+Vu$ and write $y=Vu$. Then $y^\dagger \mathcal G^+y=u^\dagger Vu$ is real. By Eqs.~\eqref{eq:density} and \eqref{eq:shell}, $y=(E-H_0)X$ for $X\in\mathcal D$. Thus $u=X$ and $(E-H)X=0$, impossible at these nodes unless $u=0$. The remaining de-embedding inverse exists by the resolvent identity $I+G_{\mathrm{op}}\Sigma_B=(I-G\Sigma_B)^{-1}$.

At the sufficient sample counts of ten single-photon and 21 pair energies, the minimum singular values of the normalized input array, output array and $G$ exceeded $2.48\times10^{-5}$, $1.68\times10^{-5}$ and $3.78\times10^{-3}$, respectively. The Loewner reconstruction recovered visible order 13 and one dark level each at $-2$ and $3$, within $3.4\times10^{-11}$, with maximum test errors below $3.46\times10^{-12}$ for reflection (absolute), $5.40\times10^{-11}$ for the kernel (relative), and $1.35\times10^{-10}$ for the inferred response (relative). Direct diagonalization confirms that the two independent dark states $|D_{13}\rangle$ and $|D_{45}\rangle$ of Eq.~\eqref{eq:pair} exhaust the null spaces of the contact map on their respective eigenspaces.

\section*{S5. Scattering equivalence and microscopic realizations}\label{sec:new5}

\textit{Four onsite realizations with a common scattering operator.}\enspace All energies below are measured in units of $\Delta$. In a shared one-photon basis $(b_1,d_1,b_2,d_2)$ take one lead with $J=4$ and $w=(1,0,1,0)^T/2$. The single-photon core Hamiltonian is
\begin{equation}\label{eq:shared}
 h=\begin{pmatrix}
 -1/2&3/2&1&0\\
 3/2&-3&0&0\\
 1&0&3&3/2\\
 0&0&3/2&7/2
 \end{pmatrix}.
\end{equation}
The cyclic determinant $\det[w,hw,h^2w,h^3w]=12375/256$ excludes isolated single-photon states in the band or at its endpoints. Outside the band, $\|h\|+\|w\|^2/J\le 45/8<2J$ excludes them on the physical branch. These diagonal and hopping elements refer to the calibration basis. The physical sites carrying the nonlinearities are specified below.

For Fig.~\ref{fig:equal}(b), define $b_\pm=(b_1\pm b_2)/\sqrt{2}$. The rows and columns of every residue matrix follow the same ordered basis of normalized symmetric pairs $|b_+ b_+\rangle$, $|b_+ b_-\rangle$, $|b_+ d_1\rangle$, $|b_+ d_2\rangle$.

Set $\lambda_1=1$, $\lambda_2=-1$, and choose $\eta_i=\pm1$ independently. Define
\begin{equation}\label{eq:branch}
 z_i=\frac{-\lambda_i\sqrt{15}+i\eta_i\sqrt{21}}{6},\qquad
 c^2=\frac{1-\sqrt{15/31}}{2},\qquad s^2=1-c^2,
\end{equation}
where $c,s>0$ and $|z_i|=1$. The physical site modes in block $i$ are $u_i=c b_i+\bar z_i s d_i$ and $v_i=-z_i s b_i+c d_i$, with real onsite Kerr shifts $\lambda_i/c^2$ and $\lambda_i/s^2$. Thus $V_\eta=\sum_{i=1}^2[(\lambda_i/c^2)|u_i u_i\rangle\langle u_i u_i|+(\lambda_i/s^2)|v_i v_i\rangle\langle v_i v_i|]$ has the form in Eq.~\eqref{eq:core}. No Kerr terms act on split occupations in the physical site basis. All four realizations share the same multiset of shifts. All physical sites couple to the lead, and the linear hopping between the two blocks remains nonzero in this basis. Let $w_{u_i}=\langle u_i|w\rangle$ and $h_{u_i v_i}=\langle u_i|h|v_i\rangle$. The oriented loop runs from the contact to $v_i$, then to $u_i$ and back to the contact. Its product $\overline{w}_{u_i}h_{u_i v_i}w_{v_i}=(a_i+i\eta_i\sqrt{651})/248$, with $(a_1,a_2)=(5,11)$, gives the phases in Fig.~\ref{fig:equal}(a).

In the normalized pair basis $|b_i b_i\rangle, |b_i d_i\rangle, |d_i d_i\rangle$, the interaction has the blocks
\begin{equation}\label{eq:unitblock}
 V_\eta^{(i)}=\begin{pmatrix}
 \lambda_i&0&\lambda_i z_i^2\\
 0&2\lambda_i&K_i z_i\\
 \lambda_i\bar z_i^2&K_i\bar z_i&19\lambda_i/4
 \end{pmatrix},\qquad K_i=\lambda_i\sqrt{30}/2,
\end{equation}
with zero entries on pair states split between blocks. The only free off-diagonal element linking $|d_i d_i\rangle$ to the other pair configurations is $\tau=3\sqrt{2}/2$ to $|b_i d_i\rangle$. Equation~\eqref{eq:branch} gives $\tau+K_i z_i=-\tau z_i^2$. Let $U_\eta$ multiply $|d_i d_i\rangle$ by $z_i^2$ and leave all other pair directions unchanged. Conjugating by $U_\eta$ makes the two total couplings into $|d_i d_i\rangle$ equal to $\lambda_i$ and $-\tau$. Hence $U_\eta H_\eta U_\eta^\dagger=H_*$ is independent of the signs. The rephased configurations lie in $\mathcal D$, so $U_\eta$ fixes the boundary frame $B$ pointwise.

The pairwise transformation in the Letter is $U=U_{\eta^\prime}^\dagger U_\eta$. Extend $U_\eta$ by the identity to configurations with either photon in the lead. The extension intertwines the full two-photon Hamiltonians because the rephased configurations lie in the kernel of the contact map. Moreover $(U_\eta-I)e^{-itH_{\mathrm{tot},0}^{(2)}}$ tends strongly to zero at both time infinities since $U_\eta-I$ has finite rank and $H_{\mathrm{tot},0}^{(2)}$ has only absolutely continuous spectral measures. Both wave operators for $(H_{\mathrm{tot},\eta}^{(2)},H_{\mathrm{tot},0}^{(2)})$ therefore differ from the common ones by the same left factor $U_\eta^\dagger$, leaving the scattering operator invariant \cite{ekstein}. The linear reference is common, so the complex connected amplitude in the same external channel basis is unchanged at all open energies and energy partitions. Equivalently, the exact compressed resolvent $B^\dagger(z-H_\eta)^{-1}B$ is independent of the signs. Figure~\ref{fig:equal}(b) shows the real entries of its dimensionless residues $B^\dagger\Pi_e B$, with the spectral projector $\Pi_e$ from Eq.~\eqref{eq:residue}. The orthonormal columns of $B$ are $|b_+b_+\rangle$, $|b_+b_-\rangle$, $|b_+d_1\rangle$, and $|b_+d_2\rangle$, with $b_\pm=(b_1\pm b_2)/\sqrt{2}$.

No nontrivial one-body unitary preserves the common $(h,w)$. Such an intertwiner fixes every $h^k w$ after phasing the common lead, and cyclicity makes it the identity. The only one-body antiunitary preserving this real calibration is complex conjugation, which flips both signs. Thus neither a one-body mode change nor overall conjugation relates $(+,+)$ to $(-,+)$. The pair unitary above need not be the symmetric square of a one-body unitary. The onsite axes differ relative to the linear dynamics, with $\|V_{++}-V_{-+}\|_{\mathrm F}^2=385/9$ in the common basis.

\textit{All onsite realizations of the Fig.~\ref{fig:equal} data.}\enspace We now show that the first three boundary moments exhaust the possibilities. A model with the same $S_1$ has the same minimal linear realization, so we hold $h,w$ fixed. Its first boundary moment must be $M_1=\mathrm{diag}(1,1,-1,-1)/4$, as follows from the weights of the displayed site axes. All contact weights are nonzero. The two eigenspaces of $M_1$ force every allowed physical site axis into one of the two planes $E_i=\mathrm{span}\{b_i,d_i\}$. In a plane with weight $\lambda_i/4$, up to site phases and permutation the two axes can be written
\[
 u=\sqrt{x}\,b+\bar z\sqrt{1-x}\,d,\qquad v=-z\sqrt{1-x}\,b+\sqrt{x}\,d,\qquad 0<x\le\tfrac12,\quad |z|=1 .
\]
The weights then give $g_u=\lambda_i/x$ and $g_v=\lambda_i/(1-x)$.

Use the corrected second moment
\[
 \mathsf N=W_2^\dagger(H^2-H_0^2)W_2-hM_1-M_1h.
\]
Writing $c_a=w^\dagger u_a$ and $f_a=(hw)^\dagger u_a$, the identity $W_2^\dagger H_0X=hW_2^\dagger X+X\overline{hw}$ gives
\[
 \mathsf N=\sum_a\big[g_a^2|c_a|^2+2g_a\,\mathrm{Re}(\bar c_a f_a)\big]P_a .
\]
For the data in Fig.~\ref{fig:equal}, $\mathsf N=\mathrm{diag}(3/4,3/4,-3/2,-3/2)$. In particular, the $b$ component of $hw$ in plane $E_i$ is $(h_{b_i b_i}+1)/2$, including the hopping $h_{b_1 b_2}=1$. Let $p_i=x(1-x)$ and $t=h_{b_i d_i}=3/2$. Equal second weights on the two axes reduce to $2t\sqrt{p_i}\,\mathrm{Re}\,z=-\lambda_i(1-2x)$. Their common ratio to the first weight is $2(h_{b_i b_i}+1)+2\lambda_i$, namely three and six.

For any such candidate put $m_i=1/p_i$. The block in Eq.~\eqref{eq:unitblock} now has the last diagonal entry $\lambda_i(m_i-3)$ and $K_i=\sqrt{2}\lambda_i(1-2x)/\sqrt{p_i}$. The equal-weight condition again implies $\tau+K_i z=-\tau z^2$. Rephasing $|d_i d_i\rangle$ as above thus transforms the interacting core to $H_*+D_{\mathrm{shift}}$, where
\[
 D_{\mathrm{shift}}=\sum_i \lambda_i(m_i-31/4)|d_i d_i\rangle\langle d_i d_i|.
\]
Both $W_2^\dagger D_{\mathrm{shift}}$ and $D_{\mathrm{shift}}W_2$ vanish. Equality of the third raw moments is therefore equivalent to
\[
 0=W_2^\dagger H_*D_{\mathrm{shift}}H_*W_2
 =\sum_i\lambda_i(m_i-31/4)q_i q_i^\dagger,\qquad q_i=W_2^\dagger H_*|d_i d_i\rangle=(\lambda_i b_i-t d_i)/2 .
\]
The two $q_i$ are nonzero and orthogonal, so $m_i=31/4$ in both planes. This fixes $x=c^2<1/2$ and the two phases in Eq.~\eqref{eq:branch} per plane. With the smaller $b$ weight assigned to $u$, phases and permutations of the site vectors do not change either sign $\eta_i$. The four sign choices are distinct and all have the same full scattering by the contact-preserving conjugation above. The three moments used here are coefficients of the rational core response, distinct from the incident-energy samples used to reconstruct it.

\textit{Common dark energy, different one-particle reductions.}\enspace A compact eigenvector of $H_*$ at $e=1/2$ is represented by
\begin{equation}\label{eq:realpair}
 X_*=\begin{pmatrix}
 -2&-3&2&-3\\
 -3&4&3&1\\
 2&3&-2&3\\
 -3&1&3&4
 \end{pmatrix}.
\end{equation}
It satisfies $X_*w=0$. On the ten-dimensional pair core the stacked map with blocks $W_2^\dagger H_*^k$, $k=0,\ldots,9$, has rank nine, so this is the only dark direction. All four realizations have $N_0(1/2)=0$ and $N_{\mathrm{vis}}(1/2)=0$. The exact compressed free-minus-interacting response has negative inertia one at $49/100$ and two at $51/100$. The only isolated-core eigenvalue of either $H_0$ or $H_*$ in this interval is the simple level $1/2$ of $H_*$, so Eq.~\eqref{eq:schur} gives $I_{\mathrm B}(e^-)=1$ and $I_{\mathrm B}(e^+)=2$. Equation~\eqref{eq:global} then gives a dark multiplicity of one. The BIC is the zero-residue tile in Fig.~\ref{fig:equal}(b).

The branch $X_\eta$ is $X_*$ with $X_{d_i d_i}=4$ replaced by $4\bar z_i^2$. In each branch $\mathrm{Tr}(XX^\dagger)=122$. For $3X_{++}$ all $3\times3$ minors vanish, whereas the principal minor on $(1,2)$ is $-69-12i\sqrt{35}$. The determinant of $3X_{-+}$ vanishes, but its principal minor on $(1,2,4)$ is $1680+276i\sqrt{35}$. Thus $XX^\dagger$ has ranks two and three, respectively. The sorted natural occupations $\nu_k$ are $(0.626983,0.373017,0,0)$ and $(0.689711,0.160016,0.150273,0)$, respectively [Fig.~\ref{fig:equal}(c)]. The one-particle purities are $3961/7442$ and $35089/66978$, differing by $280/33489$. A mode rotation acts by $X\mapsto UXU^T$ and conjugates $\rho^{(1)}$ by $U$. The Takagi factorization of $X$ realizes the pair using $\mathrm{rank}\,X$ modes. Any representation in a $k$-dimensional one-photon subspace has $\mathrm{rank}\,X\le k$.

Overall complex conjugation takes $(+,+)$ to $(-,-)$ and $(-,+)$ to $(+,-)$, and conjugates $\rho^{(1)}$ without changing its eigenvalues. Thus there are exactly two occupation spectra among all onsite realizations of the scattering data in Fig.~\ref{fig:equal}.

\begin{figure}[!htbp]
\centering\includegraphics[width=134mm]{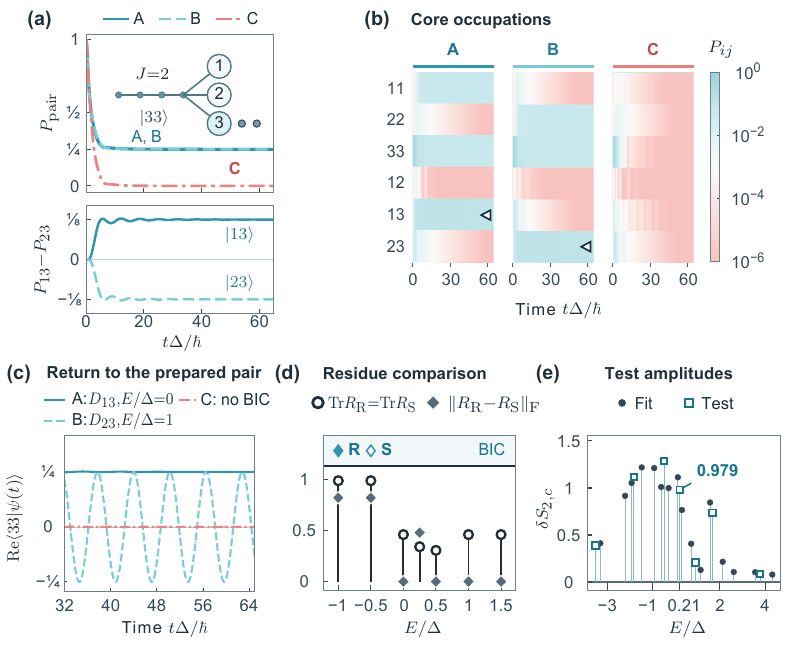}
\caption{\label{fig:replacement}Equal weights and equal traces can hide different dark states. (a) Each run starts in $|33\rangle$. The upper panel shows pair retention for A, B and C, and the lower panel shows $P_{13}-P_{23}$ for A and B. (b) Occupation probabilities for all six core configurations. The logarithmic scale saturates below $10^{-6}$. Triangles mark $|13\rangle$ at A and $|23\rangle$ at B. (c) The real part of the return amplitude distinguishes the two bound components by frequency despite their equal weights. (d) For four-mode networks R and S, circles show the common residue traces and diamonds show the Frobenius distances between residue matrices. The upper strip marks the dark levels. (e) $\delta S_{2,c}$ is the Frobenius distance between the $7\times7$ kernels divided by the R kernel norm. Dots and squares mark fit and test energies.}
\end{figure}

\textit{Replacement under a local shift.}\enspace For Fig.~\ref{fig:replacement}(a), $h=\mathrm{diag}(-1,0,1)$ and $w=(1,1,1)^T/\sqrt{3}$. The shifts are $(2,1,g_3)$ with $g_3=-2,-1,0$ at A, B, C, respectively, and $J=2$. Inside the band and at its endpoints, square summability forces the single lead amplitude to vanish. No eigenvector of $h$ is orthogonal to $w$. Outside the band the one-body self-energy has norm at most $\|w\|^2/J=1/2$, so an eigenvalue with magnitude greater than four is impossible. Also $\|H_{\mathrm{tot},0}^{(2)}\|\le 8$ and $\|V\|\le 2$.

In the order $(11,22,33,12,13,23)$ the isolated pair energies are $(0,1,2+g_3,-1,0,1)$. The columns of $X\mapsto Xw$ on $|11\rangle,|13\rangle$ are independent; the column for $|33\rangle$ completes their plane without increasing the rank. The same holds for $|22\rangle,|23\rangle$. At zero the traces of the visible residues at A and B are $14/9$ and $1$, respectively. The matrices differ by $B^\dagger|33\rangle\langle33|B\ne0$. A rank count alone misses this difference. At C neither degenerate group has a kernel. The two dark levels are isolated in $g_3$.

Raising $g_3$ from A to B replaces $|D_{13}\rangle$ at zero by $|D_{23}\rangle$ at one. After a fresh preparation of $|33\rangle$, the bound contributions to $P_{13}-P_{23}$ are $+1/8$ and $-1/8$, respectively.

The initial state $|33\rangle$ has amplitude $1/2$ in either normalized dark vector, whereas $\langle D_{23}|D_{13}\rangle=1/4$, giving squared projections of $1/4$ and $1/16$, respectively, and a bound return-amplitude contribution of $e^{-iet}/4$. The traces in Figs.~\ref{fig:replacement}(a)--\ref{fig:replacement}(c) use finite-time evolution with 300 lead sites and 745 Chebyshev terms through $t=65$, scaling the Hamiltonian by 10 \cite{33}; core and split-occupation probabilities are $\sum_{i,j=1}^3|X_{ij}(t)|^2$ and $2|X_{ij}(t)|^2$, respectively.

\textit{Four modes: identical pole lists and meromorphic traces.}\enspace Figures~\ref{fig:replacement}(d) and \ref{fig:replacement}(e) use two four-mode systems, labelled R and S to distinguish them from A and B. Take $J=2$, $h=\mathrm{diag}(-1,0,1/2,1)$ and $w=(\sqrt p,\sqrt p,\sqrt p,\sqrt q)^T$, with $p=(\sqrt{11}-2)/7$ and $q=1-3p$. Set $g_{\mathrm R}=(1,-1,-3/4,-5/2)$ and $g_{\mathrm S}=(3/2,1/4,-3/2,-3)$. The simple one-body modes have nonzero contacts and $\|h\|+\|w\|^2/J=1.5<4$. The same in-band, edge and exterior arguments as above exclude one-body point spectrum.

The split energies for $(12,13,14,23,24,34)$ are $(-1,-1/2,0,1/2,1,3/2)$ in both models. In order $(11,22,33,44)$ the double occupations have energies $(-1,-1,1/4,-1/2)$ in R and $(-1/2,1/4,-1/2,-1)$ in S. At $-1$ the three columns of the contact map for $(11,22,12)$ in R span the first two coordinate directions; the columns for $(44,12)$ in S are independent. At $-1/2$ the roles reverse, with $(44,13)$ in R and $(11,33,13)$ in S. All remaining levels have one nonzero column. Both visible spectra are therefore $(-1,-1/2,0,1/4,1/2,1,3/2)$ with ranks $(2,2,1,1,1,1,1)$. The only hidden directions are $|D_{12}\rangle$ at $-1$ in R and $|D_{13}\rangle$ at $-1/2$ in S. Both energies lie in the open pair band.

Write $p_i=w_i^2$ and $c_i=B^\dagger|ii\rangle$. For this real unit contact the dark-space projection sends $X$ to $(I-ww^T)X(I-ww^T)$. Consequently $c_i^\dagger c_i=1-(1-p_i)^2=2p_i-p_i^2$, and $c_i^\dagger c_j=-p_ip_j$ for $i\ne j$. Put $t=2p-p^2$. Because $7p^2+4p-1=0$, the fourth weight is $2q-q^2=2t$. At either negative pole, exchanging two weights $t$ for one weight $2t$ preserves the trace. At $1/4$ the exchanged weights are both $t$. The split contributions are unchanged. Equality of all traces of residues implies equality of the meromorphic traces since the responses vanish at infinity.

At $-1$, however, the residue difference is $c_1c_1^\dagger+c_2c_2^\dagger-c_4c_4^\dagger$, whose squared Frobenius norm $6t^2+2p^4-4p^2q^2$ yields a norm of $0.820065$ in the common basis shared by $h$ and $w$. This example rules out inversion from the meromorphic trace even when the pole ranks and $S_1$ are supplied.

For each model we separately generated phase-referenced scattering data on the grids of Sec.~\hyperref[sec:new4]{S4}. Inverting each dataset independently recovered four one-body modes, nine visible pair dimensions, and the correct single dark level within $4.4\times10^{-11}$, with maximum relative test errors below $5.17\times10^{-12}$ for R and $4.64\times10^{-12}$ for S. By contrast, at the test energy $0.21$, the Frobenius distance between the two kernels divided by the norm of the R kernel reaches $0.978652$.

\begin{figure}[!hb]
\centering\includegraphics[width=86mm]{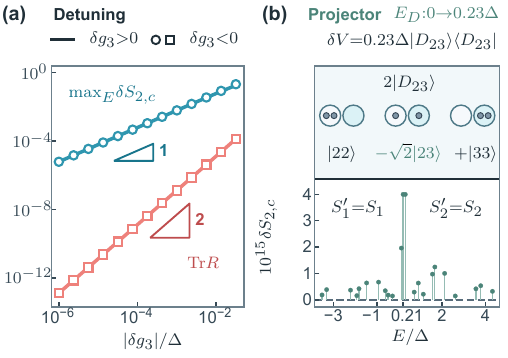}
\caption{\label{fig:foil}Detuning and an invisible energy shift. (a) Detuning the regular-energy BIC network (Model~I): maximum relative change in $S_{2,c}$ over 23 energies and trace of the emerging residue. Lines and symbols denote positive and negative detunings; triangles indicate slopes one and two. (b) A nonlocal projector containing $|23\rangle$ shifts the dark level in Model~III by $0.23\Delta$. The dashed line is exact zero, and dots show numerical roundoff in the $3\times3$ kernels relative to the perturbed kernel.}
\end{figure}

\textit{An interaction invisible to scattering.}\enspace Nonlocal projectors can be used to tailor embedded eigenvalues \cite{kuri}. For Model~III we take $J=2$, $h=\left(\begin{smallmatrix}0.43&1&1\\1&-1&0\\1&0&1\end{smallmatrix}\right)$, $w=(0.5,0,0)^T$, and $g=(1,2,-2)$. This network hosts $D=|D_{23}\rangle$ at zero energy with no free or interacting visible pole there. Adding an off-diagonal pair-hopping term contained entirely within the double-occupation subspace---such as $0.65|q\rangle\langle q|$ with $q=|22\rangle-|33\rangle$, which annihilates $D$---preserves the counting theorem because its domain and range remain supported on double occupations.

Now instead perturb the same baseline Hamiltonian by $\delta|D\rangle\langle D|$ with $\delta=0.23$. Because the split component $|23\rangle$ places this projector outside the double-occupation subspace, the normalized eigenstate $\iota D$ decouples from its orthogonal complement, on which the perturbed and unperturbed Hamiltonians coincide. All asymptotic scattering states lie in that complement, whereas the dark eigenvalue moves from zero to $\delta$. Equivalently, the resolvent difference is

\begin{equation}\label{eq:projector}
(z-H_{\mathrm{tot}}^{(2)}-\delta|\iota D\rangle\langle\iota D|)^{-1}-(z-H_{\mathrm{tot}}^{(2)})^{-1}=\left(\frac{1}{z-\delta}-\frac{1}{z}\right)|\iota D\rangle\langle\iota D|.
\end{equation}

Compressing onto the boundary annihilates this difference, leaving both the single-photon Hamiltonian and the continuous scattering dynamics completely unchanged on the fixed graph.

Figure~\ref{fig:foil}(b) verifies this exact invariance across the 23 energies of Eq.~\eqref{eq:grids}: selecting three input and three output columns from each seven-point grid to maximize the smallest singular value of the free columns yields a relative Frobenius difference of at most $3.9961\times10^{-15}$, matching Eq.~\eqref{eq:projector} to numerical roundoff.

\textit{A strict dark state is not uniformly separated from nearby models.}\enspace In Model~I, $Xw=0$ forces the first row and column of $X$ to vanish, and the first row of $HX=eX$ then forces the remaining block to have zero column sums, leaving only the direction $X=vv^T$ of Sec.~\hyperref[sec:new4]{S4}. Perturbing $g_3$ alone by $\delta$ shifts $HX$ by $\delta X_{33}|33\rangle$, which is not parallel to $X$, so every nonzero detuning destroys this dark state.

The simple isolated-core eigenvalue continues as $e_\ast+\delta/4+O(\delta^2)$ since $|X_{33}|^2=1/4$, while its normalized eigenvector shifts by $O(\delta)$, so the boundary residue trace (which measures boundary weight rather than the open-system decay rate) scales as $O(\delta^2)$. Figure~\ref{fig:foil}(a) scans both signs of detuning from $10^{-6}$ to $10^{-1.5}$ on the fixed partitions of Sec.~\hyperref[sec:new4]{S4}. At $\delta=10^{-6}$, the residue trace is $1.29\times10^{-13}$ and the maximum relative Frobenius change of the connected kernels over the 23 energies is $6.06\times10^{-6}$.

For any fixed finite set of samples regular at $\delta=0$, the transition formula of Eq.~\eqref{eq:s2} varies continuously with $\delta$ near zero. Models with different strict dark counts can therefore produce arbitrarily close data on that grid. No positive error tolerance guarantees the strict count uniformly over the admissible class at those samples. With internal loss, the Hermitian sign argument no longer applies.

\section*{S6. Finite wave packets, energy resolution and sign stability}\label{sec:new6}

\textit{Energy averaging.}\enspace In the notation of Sec.~\hyperref[sec:new2]{S2}, averaging columns coherently over partitions at fixed $E$ is allowed if the array conditions persist. Averaging across total energy is different: for $s=b$ with independent arrays, $\mathrm{Im}\,\mathcal M\succ0$ almost everywhere by Eq.~\eqref{eq:density} and full active rank, so $-\mathrm{Im}\,Z=Y(\mathrm{Im}\,\mathcal M)Y^\dagger\succ0$ almost everywhere. A continuous average $Z_{\mathrm{av}}$ with nonnegative weights over a nonzero energy bandwidth retains strict positivity of $-\mathrm{Im}\,Z_{\mathrm{av}}$, leaving the averaged pencil singular for at most $b$ real values of $t$ at every center. Consequently, the median infinitesimal jump over $2b+1$ projections vanishes even at a true BIC, motivating the finite-packet phase contrast introduced below.

\textit{Stability under measurement noise.}\enspace At a sampled node suppose the spectral-norm errors in $S_{2,c}$ and $R$ are bounded by $\epsilon$ and $\rho$. If the array errors are $\eta_\pm$, the least-squares registration permits $\rho=(\eta_++\|\widehat R\|\eta_-)/[\sigma_b(\widehat U_-)-\eta_-]$ when the denominator is positive, by applying $\widehat U_-^{+}$ to $U_-R=U_+$. Expanding the product and using $P_t=\mathrm{Re}[(1+it)Z]$ gives

\begin{equation}\label{eq:lawbound}
\|\widehat P_t-P_t\|\le r_t=\frac{\sqrt{1+t^2}}{2\pi}\left(\|\widehat R\|\epsilon+\rho\|\widehat S_{2,c}\|+\rho\epsilon\right).
\end{equation}

By Weyl's inequality, $I_t$ lies between the number of eigenvalues of $\widehat P_t$ above $r_t$ and $s$ minus the number below $-r_t$ (using $b$ if $s$ is unknown). Subtracting the left interval from the right and taking the medians of the lower and upper bounds gives an interval for the median jump. For the zero at $-3/2$ in Fig.~\ref{fig:local}, shrinking the offset from $10^{-3}$ to $10^{-4}$ lowers the smallest absolute eigenvalue over both nodes and all nine projections from $2.65\times10^{-8}$ to $2.67\times10^{-10}$; with exact registration and $\epsilon=10^{-8}$, the certified interval widens from $[0,0]$ to $[-1,1]$. When the bounds agree, they fix the median jump across the sampled interval. Interpreting it as a dark multiplicity requires excluding unresolved crossings and nearly dark resonances between the nodes.

Similarly, for the reconstructed boundary count across two regular energies $x_-<x_+$ bracketing a candidate level, write $\Xi_x=G_0(x)-G(x)$ in a common calibrated frame, let $P_x$ project onto its nonzero spectral subspace (assuming its rank has been identified), and let $\widehat{\Xi}_x$ denote a Hermitian estimate in the same frame. For nonzero active rank, define

\begin{equation}\label{eq:gap}
\gamma_x=\min_{\lambda_i(\Xi_x)\ne0}|\lambda_i(\Xi_x)|,\qquad \eta_x=\|P_x(\widehat{\Xi}_x-\Xi_x)P_x\|_2.
\end{equation}

On the common active subspace, $\eta_x<\gamma_x$ preserves every eigenvalue sign by Weyl's inequality, and the stronger condition $\|\widehat{\Xi}_x-\Xi_x\|_2<\gamma_x$ suffices as well. Structural zeros are excluded before counting so that small negative perturbations in the null space cannot introduce spurious signs.

The active subspaces at the two energies need not coincide, since each exact subspace is compared against its own estimate. Applying Eq.~\eqref{eq:cum} also requires accurate free and visible counts and isolation of the level within the interval, with active-subspace sensitivity governed by singular-value separation \cite{40}. Note that Eq.~\eqref{eq:gap} bounds perturbations directly at the level of the reconstructed matrices $\widehat{\Xi}_x$.

In the dimensionless units of Fig.~\ref{fig:regular}(b), the eigenvalue nearest zero at $x_-=0.437$ and $x_+=0.439$ is $+2.58815\times10^{-4}$ and $-2.58121\times10^{-4}$ for Model~I, compared with $+4.58413\times10^{-6}$ and $+4.75919\times10^{-6}$ for Model~II, yielding minimum endpoint gaps of $2.58\times10^{-4}$ and $4.58\times10^{-6}$ in the reconstructed boundary response.

\begin{figure}[!htbp]
\centering\includegraphics[width=104mm]{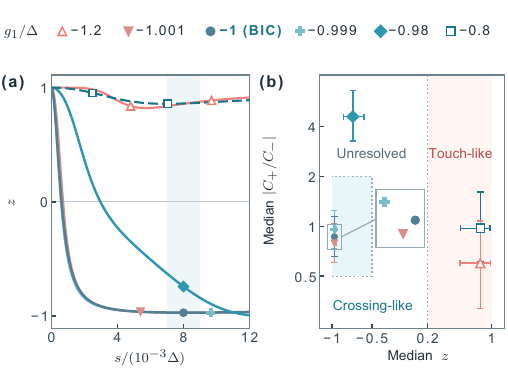}
\caption{\label{fig:bus}Finite-packet phase contrast for $g_1/\Delta=-1$ (BIC) and five BIC-free controls ($g_2=g_3=-\Delta$). (a) Phase cosine $z=\cos[\arg(C_+C_-^\ast)]$ for $C_\pm=C(E_\star\pm s)$ at $\gamma_\phi=0.0005\Delta$ before receiver noise. Shading spans the five nominal offsets. (b) Medians over 2048 simulated five-pair scans per setting with complex rms noise $3\times10^{-5}$. Bars span the 2.5th to 97.5th percentiles; filled symbols mark median $\sqrt{|C_+C_-|}>0.02$. The inset enlarges the three overlapping medians near $z=-0.97$. Section~\hyperref[sec:new6]{S6} gives the decision thresholds.}
\end{figure}

\textit{Finite-packet phase contrast.}\enspace Returning to the three-mode model of Eq.~\eqref{eq:busmatrix} ($\Delta=1$, $e=E_\star$, $g_2=g_3=-1$), we first confirm in the monochromatic lossless limit that the two bright states at $E_\star$ do not alter the order of the scattering zero. Write $a(x)=\mathrm{adj}(xI-h)w$. Each single-photon wave is proportional to $a(x)$ by a regular nonzero factor: the denominator $\det(xI-h-\gamma^+ww^T)$ cannot vanish inside the band without a decoupled single-photon mode. If $a_i(x)=\alpha_i x^2+\beta_i x+\chi_i$, then $a_i(x)a_i(E-x)$ is a quadratic in $u=x(E-x)$. In the basis $(1,u,u^2)$ the corresponding row of the coefficient matrix $D(E)$ is $(\chi_i^2+\beta_i\chi_i E+\alpha_i\chi_i E^2,\beta_i^2-2\alpha_i\chi_i+\alpha_i\beta_i E,\alpha_i^2)$. Equation~\eqref{eq:busmatrix} gives

\begin{equation}\label{eq:shelldet}
\det D(E)=-\frac{3(50E-17)(350E-619)(350E+31)}{38416000000}.
\end{equation}

Three distinct lower energies $x<E/2$ give a nonsingular Vandermonde matrix in $u$. Hence each projection $Q_0^\dagger U_\pm$ onto the three double occupations has rank two and a simple determinant zero at $e=17/50$, with common left null vector $z=(6,-2,-1)^T$. The free boundary value $\mathcal G^+$ is analytic nearby: the edge matrices in Sec.~\hyperref[sec:new4]{S4} are nonsingular and the sums of band edges are $-6,0,6$.

Set $C_g=\mathrm{diag}(g,-1,-1)$ with $g=g_1$ and $\mathcal M_g=C_g^{-1}-Q_0^\dagger \mathcal G^+Q_0$. In Eq.~\eqref{eq:s2} the transition operator is $Q_0\mathcal M_g^{-1}Q_0^\dagger$ at regular energies. As in Sec.~\hyperref[sec:new2]{S2}, a null vector $y$ of $\mathcal M_g(e)$ has zero weight in Eq.~\eqref{eq:density}. Equation~\eqref{eq:shell} gives $Q_0y=(e-H_0)Y$ with $Y\in\mathcal D$. Since $\mathcal G^\pm(e)(e-H_0)Y=Y$, we have $y=C_gQ_0^\dagger Y$ and $H_gY=eY$. Conversely, each dark pair gives a source in both null spaces. Neither bright state contributes.

At $g=-1$ the common kernel is spanned by $z$. Holding $X$ in Eq.~\eqref{eq:busmatrix} fixed, differentiate $\mathcal G^+(E)(E-H_0)X=X$ and use its advanced counterpart on the left. Since $Q_0z=(e-H_0)X$, this gives

\begin{equation}\label{eq:busderiv}
z^\dagger\mathcal M_{-1}'(e)z=-(Q_0z)^\dagger \mathcal G^{+\prime}(e)(e-H_0)X=\langle X,X\rangle=93.
\end{equation}

Thus $\det\mathcal M_{-1}$ has a simple zero, not a triple zero: the complementary block $N$ on $z^\perp$ is invertible and its Schur correction is second order. The overlaps with $z$ vanish on both sides, suppressing the pole of the inverse. Only $N^{-1}$ survives between the projected waves at $e$. For each control, $\mathcal M_g(e)=\mathcal M_{-1}(e)+(1+1/g)e_1e_1^T$. Since $e_1^Tz=6$, eliminating the scalar block along $z$ cancels the rank-one update on $z^\perp$. The same $N^{-1}$ remains.

The central connected kernels therefore coincide and have rank two. Their determinants contain the two simple external zeros divided by $\det\mathcal M_g$. The smallest singular value vanishes linearly for equal shifts and quadratically in all five controls. For the packet centers specified below, the two nonzero singular values at $e$ are $4.95660$ and $0.08303$ in units of $\Delta^{-1}$. The normalization denominator of Eq.~\eqref{eq:packetobs} is nonzero there for this monochromatic matrix, so the same orders apply to its complex ratio before averaging.

To model finite-duration packets, we project the connected kernel between three incoming and three outgoing Gaussian wave packets whose centers (as fractions of the open single-photon interval at fixed total energy) are $(0.345,0.406,0.471)$ and $(0.354,0.415,0.478)$. Each packet has intensity rms width $0.004$ in energy, truncated at four widths so disjoint supports remove independent propagation, and the complex amplitudes are averaged over a Gaussian total-energy intensity profile of rms width $0.003$.

For Figs.~\ref{fig:bus}(a) and \ref{fig:bus}(b), we evaluate the vacuum-to-pair coherence accessible via joint microwave quadratures \cite{eichler,yang}. With $\hbar=1$, local dephasing operators $\sqrt{2\gamma_\phi}\,n_j$ ($\gamma_\phi=0.0005$) contribute an effective non-Hermitian term $-i\gamma_\phi\sum_j n_j^2$ in this block, shifting $h$ by $-i\gamma_\phi I$ and $g_j$ by $-2i\gamma_\phi$. For the projected matrix $S=S_{2,c}^{\rm wp}$ we define

\begin{equation}\label{eq:packetobs}
C=\frac{\det S}{S_{22}\,\mathrm{cof}_{22}(S)},\qquad z=\cos[\arg(C_+ C_-^*)],\qquad r=|C_+/C_-|,\qquad m=\sqrt{|C_+ C_-|}.
\end{equation}

The denominator exceeds $2.0\times10^{-6}$ in modulus over all 481 simulated centers per setting before receiver noise. For invertible $S$, $1/C=S_{22}(S^{-1})_{22}$ is an entry of the relative gain array \cite{rga}, which cancels multiplicative row and column gain factors after projection (leaving only intrapacket dispersion and additive leakage). At offsets $\pm0.008$ about $E_\star$, $(z,r)$ is $(-0.970,0.869)$ at equal shifts, $(0.861,0.986)$ at $g_1=-0.8$, $(0.857,0.598)$ at $-1.2$, and $(-0.741,4.727)$ at $-0.98$, where the phase alone resembles a reversal but the large amplitude ratio flags the asymmetry.

In the noisy scan simulations of Fig.~\ref{fig:bus}(b), each scan samples five pairs of centers $E_c\pm s$, with $E_c-E_\star$ uniform within $\pm0.001$ and five spacings running uniformly from $0.007$ to $0.009$ plus a common uniform shift within $\pm0.00025$. We interpolate the complex matrices before adding errors. Setting $t=\pm s/0.008$, each row and column receives a new factor $\exp(0.06Z+0.3iG)$ at each energy, with $Z$ a circular complex Gaussian of unit rms and $G$ an independent standard real Gaussian. In addition, each matrix entry receives the multiplicative factor $1+0.0003U+0.0001tV$ and the additive error

\begin{equation}\label{eq:packetnoise}
N(t)=\epsilon(0.70B+0.25tH+\sqrt{0.4475}\,Z_t),\qquad \epsilon=3\times10^{-5}.
\end{equation}

Here all complex Gaussians have unit rms and are independent across entries and scans; $U,V,B,H$ persist throughout a scan while $Z_t$ is redrawn. Thus $\epsilon$ represents the absolute rms uncertainty on each estimated amplitude (about $0.1\%$ of an rms entry) at $|t|=1$ across 2048 simulated scans per setting.

Using the medians of $z$, $r$, and $m$ across the five pairs, we classify a scan as crossing-like if $z<-0.5$, $0.5<r<2$, and $m>0.02$, as touch-like if $z>0.2$ and $m<0.02$, and as unresolved otherwise. At $\epsilon=10^{-4}$ the two distant controls give 1814 and 1863 touch-like traces while all others are unresolved; at the noise level of Fig.~\ref{fig:bus}(b), replacing the cross-ratio phase by the raw determinant phase reduces the number of correctly identified scans for $g_1=-1,-0.8,-1.2$ to 1170, 1209, and 1163.

With dephasing and complex rms noise $3\times10^{-5}$ per entry, all 2048 equal-shift scans are crossing-like. Of 2048 scans per control, 2047 at $+0.2\Delta$ and 2048 at $-0.2\Delta$ are touch-like (with one unresolved), while a $0.02\Delta$ offset is always unresolved [Fig.~\ref{fig:bus}(b)]. At $\pm0.001\Delta$ neither control supports a BIC, yet every scan mimics the crossing, as shown alongside the equal-shift result in the inset of Fig.~\ref{fig:bus}(b). At pulse bandwidth $\sigma_E\sim\hbar/T$, a quasi-BIC with linewidth well below $\sigma_E$ can yield the same phase reversal.

\section*{S7. Circuit realization and additional escape channels}\label{sec:new7}

\begin{figure}[!htbp]
\centering\includegraphics[width=178mm]{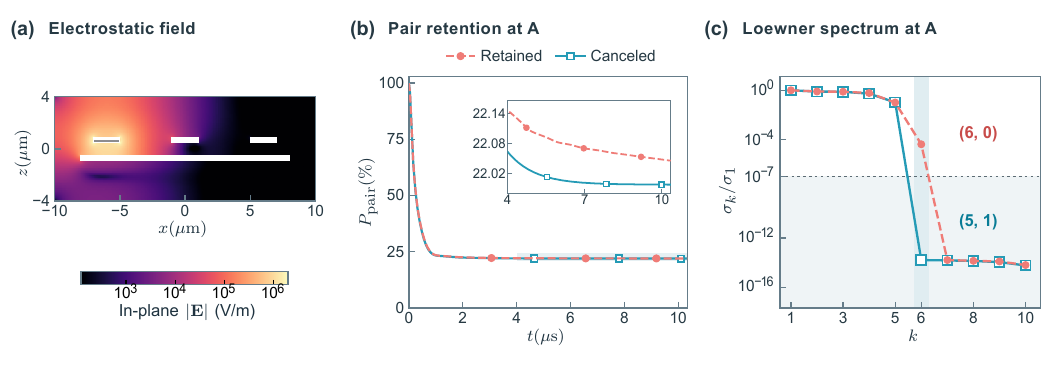}
\caption{\label{fig:device}Bias A with direct hopping retained or ideally canceled. (a) Electrostatic field in the symmetry plane with the left island at 1 V and the other electrodes grounded. (b) Pair retention from independent preparations; the inset enlarges the late-time traces. (c) Loewner spectra, where each ordered pair gives the visible dimension and dark count.}
\end{figure}

\textit{Parasitic hopping at bias A.}\enspace At bias A, finite-time pair retention barely changes when weak direct hopping destroys the BIC [Fig.~\ref{fig:device}]. We solve the electrostatic problem for four equipotential conductors in a grounded $20\times8\times8\,\mu{\rm m}^3$ vacuum box in Python on a nonuniform, face-aligned grid. The flux on each conductor gives the capacitance matrix. We map the mutual capacitances to hopping in a weak-coupling circuit model \cite{39}, fixing the mean bus coupling to $\Delta/\sqrt{3}$ while keeping the detunings and Kerr shifts prescribed. For $\Delta/(2\pi\hbar)=1$ MHz, $J=2$, and the shifts of Sec.~\hyperref[sec:new5]{S5}, the rounded model is

\begin{equation}\label{eq:device}
h=\begin{pmatrix}-1&u&v\\u&0&v\\v&v&1\end{pmatrix},\quad w=(0.5653,0.5653,0.6015)^T,\quad (u,v)\simeq(3.7\times10^{-5},8.4\times10^{-3}).
\end{equation}

Setting $u=v=0$ at fixed $w$ gives an ideal cancellation control. The core populations at $10.35\,\mu{\rm s}$ are $22.05\%$ with hopping and $22.00\%$ without it [Fig.~\ref{fig:device}(b)]. Inverting separate synthetic scattering records (20 sampled reflections and 12 connected $3\times3$ matrices) gives a sixth normalized Loewner singular value of $4.11\times10^{-5}$ with hopping and below $10^{-13}$ without it [Fig.~\ref{fig:device}(c)]. At a relative cutoff of $10^{-7}$, the visible dimension drops from six to five, leaving zero and one dark state, respectively. A second edge-refined mesh gives the same counts.

\textit{Transmon-bus circuit realization and auxiliary loss.}\enspace To verify that the destructive interference survives realistic superconducting transmon charge matrix elements \cite{koch}, we replace the tight-binding lead by a common loaded LC bus mode. Quoting frequencies in MHz relative to a 5000 MHz carrier per excitation (so $\Delta$ corresponds to 95 MHz), we form the three-site rotating-wave block $h_{\mathrm{c}}=95[h+(0.7054-2/3)ww^T]$ using $h$ and $w$ from Sec.~\hyperref[sec:new4]{S4} and couple it to the bus via $95w$; the rank-one loading term annihilates $X$. Diagonalizing each transmon in the charge basis $|n|\le44$ gives the relative transition matrix elements $r_i=|n_{12}^{(i)}|/(\sqrt2\,|n_{01}^{(i)}|)$. Rescaling the double-occupation amplitudes to $Y_{ii}=X_{ii}/r_i$ (with $Y_{ij}=X_{ij}$ for $i\ne j$) keeps the bus emission proportional to $Xw$, provided the anharmonicities satisfy

\begin{equation}\label{eq:chip}
U_i=(1-r_i^2)[32.30-2(h_{\mathrm{c}})_{ii}]-95r_i^2,
\end{equation}

which yields $U=(-96.037,-91.990,-95.035)$ MHz and $r=(0.99049,0.99069,0.99054)$. In a second control design, we raise $U_1$ by 19 MHz and recalculate the capacitances and Josephson energies to preserve the one-excitation block. Inverting the charging matrix produces positive ground capacitances and all six positive mutual capacitances in both designs (the smallest being $0.000714$ fF), with the one-excitation blocks agreeing within $8\times10^{-12}$ MHz. At a dimensionless singular-value cutoff of $10^{-8}$, the stacked bus-contact maps have rank four in the one-excitation sector for both designs, and ranks nine and ten in the ten-dimensional pair sector, with a pair eigen-residual of $1.15\times10^{-10}$ MHz in the BIC design.

Because $X$ has rank two, any second escape channel whose coupling vector is not collinear with $w$ opens a radiative decay path. In an auxiliary common-island circuit with loading $0.038ww^T$, a flat independent bath with coupling rows $M_{\mathrm{b}}$ adds a decay rate $2\|M_{\mathrm{b}} X\|_F^2/\|Y\|_F^2$. With $\hat w=w/\|w\|$, $\|X\|_2=(3+\sqrt{177})/2$, $\|Y\|_F^2=93.79$, and $\sigma_1^2(M_{\mathrm{b}})=47.5$ MHz, $\|M_{\mathrm{b}}(I-\hat w\hat w^T)\|_F/\sigma_1<0.01218$ keeps the added linewidth below 10 kHz for any coupling direction.

\end{document}